\documentclass[a4paper,fleqn]{cas-sc}

\usepackage{float}
\usepackage[authoryear]{natbib}

\def\tsc#1{\csdef{#1}{\textsc{\lowercase{#1}}\xspace}}
\tsc{WGM}
\tsc{QE}

\newtheorem{theorem}{Theorem}
\newtheorem{lemma}[theorem]{Lemma}
\newproof{proof}{Proof}

\newcommand\restr[2]{{  \left.\kern-\nulldelimiterspace  #1 \vphantom{\big|} \right|_{#2}  }}
\newcommand{\equivclass}[1]{  #1/{\sim}}
\newcommand{\mycomment}[1]{}
\usepackage{mathtools}

\DeclarePairedDelimiter\floor{\lfloor}{\rfloor}

\begin{document}
\let\WriteBookmarks\relax
\def\floatpagepagefraction{1}
\def\textpagefraction{.001}

\shorttitle{}    

\shortauthors{}  

\title [mode = title]{Graph-based flood-wave tracking from multi-station water-level time series: a case study on the Tisza River, Central Europe}  

\tnotemark[1] 


\author[1]{Zsolt Vizi}[
    orcid=0000-0003-2568-8633,
]
\cormark[1]
\fnmark[1]
\ead{zsvizi@math.u-szeged.hu}
\credit{Conceptualization, Methodology, Formal analysis, Writing - Original Draft, Writing - Review \& Editing, Supervision}
\affiliation[1]{
    organization={University of Szeged, Bolyai Institute},
    addressline={Aradi Vértanúk Tere 1}, 
    city={Szeged},
    postcode={6720}, 
    country={Hungary}
}

\author[1]{Marcell Dabis}
\ead{dabis.marcell529@gmail.com }
\credit{Methodology, Software, Formal analysis, Visualization, Investigation}

\author[1]{Norbert Deák}
\ead{thedeaknorbert@gmail.com }
\credit{Software, Visualization}

\author[1]{Balázs Mindszenti}
\ead{mindszenti.balazs@gmail.com }
\credit{Software, Visualization}

\author[2]{Péter Kozák}[
    orcid=0000-0001-9391-2823
]
\ead{kozak.peter@uni-nke.hu}
\credit{Conceptualization, Resources, Writing - Review \& Editing}
\affiliation[2]{
    organization={Water Management Directorate of Alsó-Tisza},
    addressline={Stefánia 4}, 
    city={Szeged},
    postcode={6720}, 
    country={Hungary}
}

\author[2]{István Fehérváry}[
    orcid=0000-0002-2519-2008
]
\ead{FehervaryI@ativizig.hu}
\credit{Conceptualization, Validation, Investigation, Resources, Data Curation, Writing - Original Draft, Writing - Review \& Editing}

\cortext[1]{Corresponding author}

\begin{abstract}
    Flood-wave propagation in regulated lowland rivers is difficult to reconstruct from long-term multi-station water-level records because hydrograph peaks may be delayed, attenuated, split, merged, or transformed between gauging stations. We introduce a graph-based framework for the reproducible identification and analysis of such propagation patterns. Local water-level peaks are represented as vertices of a directed graph, while edges connect temporally plausible peaks at consecutive downstream stations according to prescribed propagation-time bounds. The resulting graph is directed and acyclic, allowing flood waves to be formally represented through equivalence classes of characteristic paths while retaining ambiguous peak associations. A graph-reduction procedure further enables analysis of propagation between selected river-section boundaries without losing the corresponding flood-wave counts and peak-to-peak propagation times. The framework is demonstrated using long-term water-level records from six gauging stations along the highly regulated Tisza River in Central Europe. For five consecutive river sections, the method identified 630--1,615 flood waves, with mean peak-to-peak propagation times of 2.65--4.09 days and apparent propagation speeds of 39.0--83.1 $\mathrm{km}/{\mathrm{day}}$. The proposed representation provides a reproducible basis for comparing flood-wave propagation patterns between river sections and analysing their long-term variability.
\end{abstract}


\begin{highlights}
\item A graph framework tracks flood waves across multi-station water-level records.
\item Directed graph paths represent temporally plausible downstream peak propagation.
\item Graph reduction preserves flood-wave counts and peak-to-peak travel times.
\item The framework reveals reach-specific propagation patterns along the Tisza River.
\end{highlights}


\maketitle

\section{Introduction}

    The Tisza River is one of the principal river systems of the Carpathian Basin and one of the major tributaries of the Danube. Its Hungarian reach constitutes a strongly regulated lowland river system whose present-day morphological and hydraulic characteristics have been profoundly influenced by river regulation and flood-protection works implemented since the nineteenth century. Meander cut-offs, levee construction, bank-protection works, and the artificial confinement of the floodplain substantially altered river length, longitudinal slope, channel geometry, and channel--floodplain connectivity. The long-term consequences of these interventions have been documented by \cite{Schweitzer2015} and \cite{Kiss2008}, demonstrating that the present-day river system continues to reflect the effects of historical engineering works.

    The Hungarian Tisza exhibits pronounced longitudinal variability in its geomorphological and hydraulic characteristics. Individual reaches differ in channel slope and geometry, floodplain width and land cover, degree of regulation, tributary influence, and local conveyance conditions. Morphological responses to river regulation have likewise varied spatially because meander cut-offs, revetments, hydraulic structures, and floodplain confinement imposed different controls along the river. \cite{Kiss2008}, \cite{Amissah2018}, and \cite{Kiss2021} demonstrated that changes in channel geometry, channel incision or aggradation, and the development of the confined floodplain can substantially modify flood conveyance and consequently affect flood-stage conditions.

    Floodplain processes provide an additional source of spatial and temporal variability. Within artificially confined floodplains, overbank sedimentation may progressively modify floodplain topography and reduce the effective cross-sectional area available for flood conveyance. At the same time, the structure and density of floodplain vegetation influence hydraulic roughness and the distribution of flow between the channel and floodplain. \cite{Kiss2019} and \cite{Kiss2021} showed that vegetation development and the expansion of invasive species can considerably increase floodplain roughness and reduce conveyance capacity, with measurable effects on flood stages. These findings demonstrate that observed water-level time series reflect not only the downstream propagation of discharge but also the integrated effects of spatially variable channel and floodplain characteristics.

    Flood-wave propagation along a large regulated river therefore cannot generally be represented as a simple downstream translation of an invariant hydrograph. A flood peak observed at an upstream gauging station may be delayed, attenuated, prolonged, or otherwise transformed during downstream propagation. Tributary inflows, floodplain storage, backwater effects, and spatial variations in channel and floodplain conveyance may further modify the timing and shape of stage hydrographs. As described by \cite{Vagas1982}, interactions between flood waves on the Tisza and its major tributaries may produce complex and multi-peaked water-level records, particularly when individual flood events overlap in time.

    Consequently, the objective identification of corresponding flood-wave peaks in long-term, multi-station observations is not straightforward. A single upstream peak may be temporally compatible with more than one downstream local maximum, while an individual downstream peak may be associated with several preceding upstream peaks. During propagation, hydrograph maxima may attenuate, split, merge, or develop into plateau-like features. Manual matching of corresponding flood-wave peaks therefore becomes increasingly subjective and difficult to reproduce when multiple gauging stations and several decades of observations are analysed simultaneously. A systematic computational framework is required to preserve both the longitudinal ordering of the monitoring network and the potentially ambiguous temporal relationships between detected peaks.

    Graph theory provides a natural framework for representing complex relationships among observations. In time-series analysis, graph-based transformations have been used to encode temporal structure into network topology. \cite{Lacasa2008} introduced the visibility-graph approach, in which individual observations of a time series are represented as graph vertices and edges are established according to geometric visibility criteria. Subsequent hydrological applications extended this concept to river-flow records. \cite{Braga2016} demonstrated that horizontal visibility graphs can be used to characterize temporal structures in river-flow fluctuations, while \cite{Ghimire2020} applied graph-based representations to investigate scale-dependent streamflow dynamics and predictability. At larger spatial scales, \cite{Leonard2017} showed how graph structures can support the representation and analysis of connectivity within complex hydrological and river-network systems. Together, these studies demonstrate the potential of graph-based abstractions for extracting structured information from large hydrological datasets.

    The framework proposed in the present study differs fundamentally from both visibility-graph approaches and graph representations based directly on physical river-network topology. Previous graph-based studies have demonstrated that hydrological time series and river-network connectivity can be transformed into structured network representations for the analysis of temporal dependence, complexity, and spatial connectivity \cite{Lacasa2008, Braga2016, Ghimire2020, Leonard2017}. Rather than constructing edges according to geometric visibility between observations or representing the physical drainage network itself, the proposed method constructs a directed graph from detected water-level peaks at spatially ordered gauging stations. Local stage peaks are represented as vertices, whereas directed edges represent temporally admissible associations between peaks detected at consecutive downstream stations. The spatial ordering of the gauging stations constrains the direction of possible connections, while the temporal criteria determine whether two detected peaks may belong to the same downstream propagation structure.

    An important feature of this representation is that ambiguous peak associations are retained rather than eliminated by imposing a unique upstream--downstream correspondence. The identification and separation of hydrological events from continuous records is known to be sensitive to methodological choices, particularly in the presence of overlapping or multiple-peak events \cite{Tarasova2018, Fischer2021, Giani2022}. Automated event-identification studies have therefore emphasized the importance of reproducible criteria for distinguishing individual events and reducing the subjectivity inherent in manual hydrograph interpretation \cite{Tarasova2018, Giani2022, Zhang2021}. In the present framework, if more than one downstream peak satisfies the temporal conditions for association with an upstream peak, all admissible connections remain represented in the graph. Similarly, several upstream peaks may be connected to the same downstream peak. The resulting branching and cross-linking structures therefore preserve the ambiguity inherent in the observed stage records and allow alternative propagation pathways to be represented explicitly.

    The proposed framework is not intended to replace physically based hydrodynamic modelling or to infer the underlying hydraulic mechanisms responsible for a particular hydrograph transformation. Instead, it provides a formal, data-driven representation of observed water-level time series from which spatially and temporally consistent peak associations can be identified reproducibly. Automated extraction of flood and runoff events from long hydrological records has been shown to support large-sample analyses, flood statistics, model evaluation, and comparative hydrology by providing consistent event definitions across extensive datasets \cite{Tarasova2018, Fischer2021, Zhang2021, Giani2022}. Transforming long historical records into such a structured representation similarly enables the automated processing of multi-station datasets and provides a basis for constructing flood-wave event databases from which flood-wave counts, peak-to-peak propagation times, apparent propagation speeds, and long-term reach-scale statistics can be derived.

    The principal methodological contribution of this study is therefore a formal graph-based framework for the reproducible identification and analysis of flood-wave propagation patterns from long-term, multi-station water-level records. The need for objective and transferable event-identification procedures has been emphasized in recent hydrological studies, particularly because event definitions derived from continuous time series may otherwise depend strongly on methodological choices and expert judgement \cite{Tarasova2018, Fischer2021, Giani2022}. The framework formally defines local peaks, temporally admissible downstream associations, characteristic paths, and flood waves. Flood waves are represented as equivalence classes of characteristic paths, ensuring that multiple alternative paths connecting identical source and destination vertices are not counted as separate flood waves. The use of graph structures to represent complex hydrological relationships and connectivity has also been demonstrated in previous hydrological applications \cite{Leonard2017, Lacasa2008, Braga2016, Ghimire2020}. A graph-reduction procedure further enables the analysis to focus on selected gauging stations or river sections while retaining the information that a continuous connection exists through the intervening monitoring network.

    The framework is applied along the Hungarian reach of the Tisza River, from Tiszabecs to Szeged, using daily water-level records from a sequence of downstream-ordered gauging stations. Long-term and spatially extensive flood databases have been shown to provide a valuable basis for comparative flood research, regional analysis, and the identification of systematic hydrological patterns \cite{Hall2015}. Similarly, automated extraction of hydrological events from continuous daily records enables consistent large-sample comparison across stations and time periods \cite{Fischer2021, Giani2022}. The investigated station configuration covers river sections with contrasting longitudinal, geomorphological, and hydraulic characteristics, while all sections are analysed within the same methodological framework. Flood-wave counts, peak-to-peak propagation times, apparent peak-to-peak propagation speeds, annual propagation indicators, and reduced graph representations are used to evaluate how consistently the proposed approach can extract comparable information from long-term water-level records along a large regulated river system.

\section{Materials and methods}

    \subsection{Study Area}

\begin{figure}[H]
            \centering
            \includegraphics[width=0.85\linewidth]{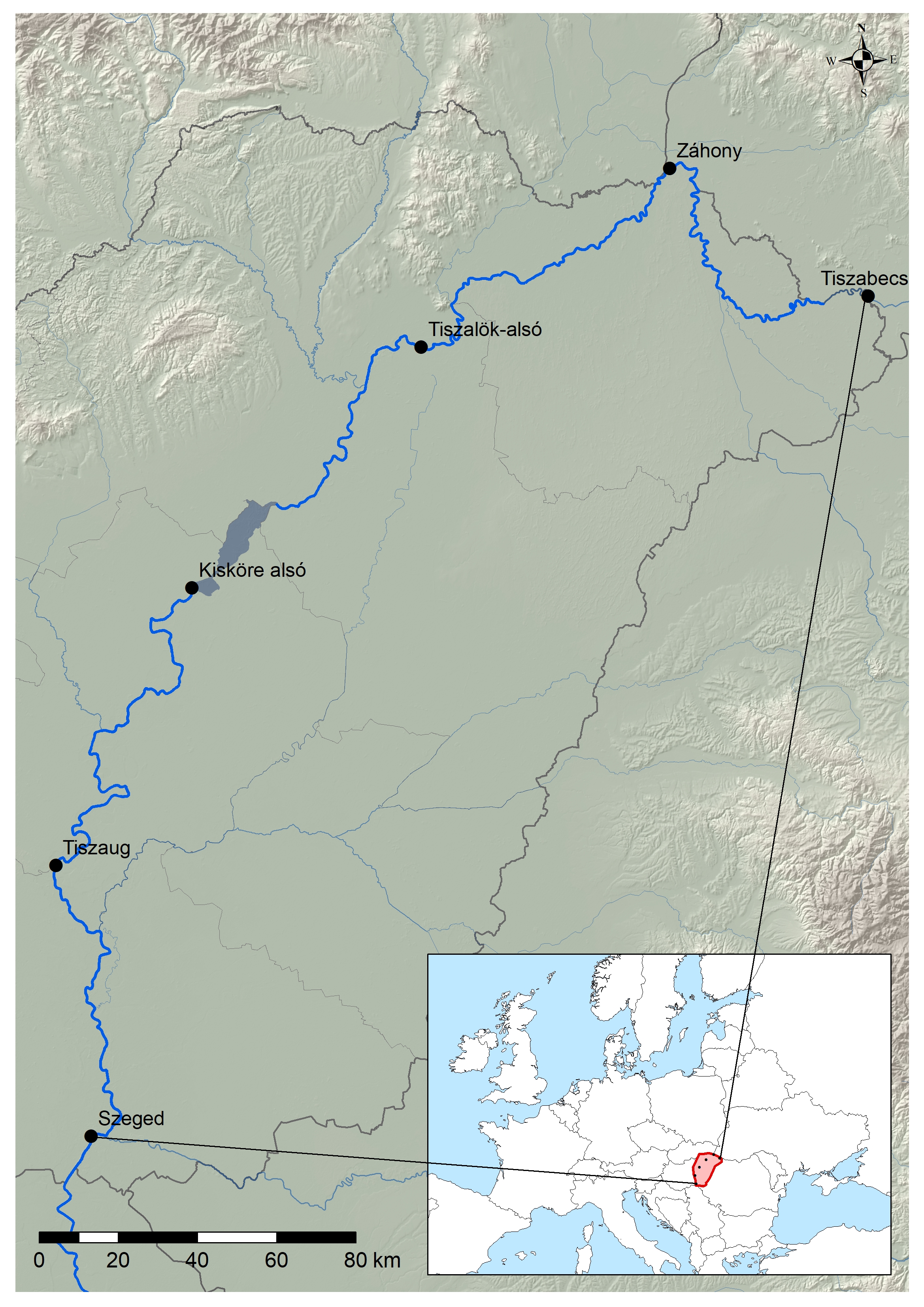}
            \caption{Location of the six gauging stations used in the analysis along the Hungarian reach of the Tisza River. The investigated river section extends from Tiszabecs to Szeged. The inset shows the location of the Tisza River basin within Europe.}
            \label{fig:study_area}
        \end{figure}

        The study covers the Hungarian reach of the Tisza River from Tiszabecs in northeastern Hungary to Szeged in the southern part of the country (Fig.~\ref{fig:study_area}). The Tisza has a total catchment area of approximately 157,000~km$^2$ and a total length of about 946~km, of which approximately 587~km lie within Hungary \citep{Vagas1982,Rakonczai2011}.

        The Hungarian reach is predominantly lowland in character, although its longitudinal hydraulic properties vary considerably along the river. The study domain was therefore represented by a sequence of gauging stations located along the main stem and unambiguously ordered by river kilometre.

        Six gauging stations were used in the analysis: Tiszabecs (744.3 river km), Záhony (628.2 river km), Tiszalök (518.1 river km), Kisköre (403.1 river km), Tiszaug (267.6 river km), and Szeged (173.6 river km). Ordered by decreasing river kilometre, these stations form a continuous downstream monitoring sequence from Tiszabecs to Szeged. This spatial arrangement provides the ordered station structure required by the graph-based flood-wave tracking framework.

    \subsection{Data}

        The analysis is based on daily water-level time series recorded at the six selected gauging stations. The dataset contains the spatial position and downstream order of the stations, daily water-level observations, and the gauge zero-point elevation associated with each station. The water-level data were provided by the Lower Tisza Water Directorate (ATIVIZIG) and originate from official gauging-station records.

        The analysis covers the period from 1 January 1980 to 31 December 2019, comprising 14,610 daily time steps. The choice of 1980 as the starting year has both methodological and hydrological justification. By this time, the principal barrages influencing the hydrological regime of the investigated Hungarian Tisza had already been constructed and brought into operation. The Tiszalök Barrage became operational in 1954 and the Kisköre Barrage in 1973. The post-1980 period therefore represents a regulated river-system state in which the effects of these hydraulic structures are already embedded in the observed water-level regime. The objective of the study is not to compare pre- and post-barrage conditions, but to analyse a long and more internally consistent regulated period.

        The daily temporal resolution also defines the temporal precision of the derived propagation metrics. The aim of the graph-based analysis is not to reconstruct sub-daily hydrodynamic processes, but to identify local water-level peaks reproducibly in long multi-station records and to evaluate their temporal relationships between stations. Consequently, the resulting peak-to-peak propagation times are resolved at daily precision. Station selection was therefore constrained so that the expected propagation time between consecutive gauging stations is at least approximately one day, consistent with the adopted minimum admissible propagation time of $\alpha=1$ day.

        Water levels are provided as relative gauge readings in centimetres. For consistent treatment of the long-term records, zero-point-corrected water-level series were used. The river kilometre and gauge zero-point elevation of each station are summarised in Table~\ref{tab:gauge_zero_points}.

        \begin{table}[!h]
            \centering
            \caption{River kilometre and gauge zero-point elevation of the gauging stations used in the analysis.}
            \label{tab:gauge_zero_points}
            \begin{tabular}{||p{3.0cm} | p{2.7cm} | p{3.8cm}||}
                \hline
                \textbf{Station} &
                \textbf{River kilometre} &
                \textbf{Gauge zero-point elevation} \\ [0.5ex]
                \hline
                Tiszabecs & 744.3 & 115.30 m a.s.l. \\
                \hline
                Záhony & 628.2 & 98.14 m a.s.l. \\
                \hline
                Tiszalök & 518.1 & 89.34 m a.s.l. \\
                \hline
                Kisköre & 403.1 & 81.32 m a.s.l. \\
                \hline
                Tiszaug & 267.6 & 77.56 m a.s.l. \\
                \hline
                Szeged & 173.6 & 73.70 m a.s.l. \\ [1ex]
                \hline
            \end{tabular}
        \end{table}

        The gauge zero-point elevations allow relative water-level readings to be converted to absolute water levels. If $H_{\mathrm{rel}}$ denotes the relative water level in centimetres and $H_0$ denotes the gauge zero-point elevation in metres above sea level, the absolute water level is calculated as

        $$
        H_{\mathrm{abs}} =
        \frac{H_{\mathrm{rel}}}{100} + H_0.
        $$

        The graph-based peak-detection procedure relies primarily on the timing of local water-level maxima and therefore does not require absolute water levels for graph construction itself. Absolute water levels were, however, used to calculate the mean longitudinal water-surface slope between consecutive selected gauging stations, providing supplementary physical context for the interpretation of graph-derived propagation times.

        For an upstream station $u$ and a downstream station $d$, the water-surface slope was calculated as

        $$
        \mathrm{WS}_{u,d} =
        \frac{H_u - H_d}{\mathrm{RK}_u - \mathrm{RK}_d},
        $$

        where $H_u$ and $H_d$ denote the absolute water levels at the upstream and downstream stations, respectively, and $\mathrm{RK}_u$ and $\mathrm{RK}_d$ denote their river-kilometre positions. Because river kilometre decreases in the downstream direction, $\mathrm{RK}_u-\mathrm{RK}_d$ represents a positive longitudinal distance. The resulting slope is obtained in m~km$^{-1}$ and was multiplied by 100 to express it in cm~km$^{-1}$. Water-surface slope was calculated separately for each pair of consecutive investigated gauging stations.

    \subsection{Mathematical Foundations}
        The measurement points we investigate --- also called \textit{stations} --- are located along a river (in the case study, the Tisza River), and each is associated with time series data. We want to preserve the natural ordering of stations, determined by their locations on the riverside. For this purpose, we use the river kilometer distance from the river mouth for a station.
        Another valuable piece of information about a given station is the altitude of its zero point, the location where the water level is considered to be zero, assuming a low-level river is negative in water level. The altitude of the zero point enables us to convert relative water-level measurements into absolute values. In the following, we give a formal definition of the stations.
        We say that the set of \textit{stations} consists of triplets such as
        $$\mathbf{S} \coloneqq \{ (\sigma, \rho, \nu) : \sigma \text{ is a sequence of characters, } \rho \in \mathbb{R}^{+}\text{ , } \nu \in \mathbb{R} \},$$ 
        where $\sigma$ is the descriptor of the measuring point (mostly the name of the station), $\rho$ is the corresponding river kilometer distance from the river mouth, and $\nu$ denotes the altitude of the zero point (in meters). Let $K$ denote the number of stations, i.e., $|\mathbf{S}| = K$.

        The elements of the above-mentioned triplet contain all the information we need for our analysis; thus, we will refer to the elements of $\mathbf{S}$ as stations. 
        It is important to note that the altitude of a zero point can change over time; thus, the value of $\nu$ denotes the most recent value for the altitude of the zero point.
        In our implemented approach, we proceed along the river from the furthest to the closest station, measured from the river mouth. To compare stations by location, we introduce an ordering on $\mathbf{S}$.
        Let us consider stations $s, \hat{s} \in \mathbf{S} $ with $s = \left( \sigma, \rho, \nu \right), \hat{s}= \left( \hat{\sigma}, \hat{\rho}, \hat{\nu} \right)$. We say that $s$ \textit{precedes} $\hat{s}$ if and only if $\hat{s}$ is closer to the river mouth than $s$, i.e.
        $$ s \leq \hat{s} \iff \hat{\rho} \leq \rho.$$

        Note that $\left( \mathbf{S},  \leq \right)$ is a well-ordered set, since the ordering relation is reflexive, transitive as well, and any given non-empty subset of $\mathbf{S}$ has a minimal element, which is the station furthest away from the river mouth.
    
        In the following, the set of the first $N$ natural numbers $\{ 1, 2, \dots, N\}$ is denoted by $\mathbb{N}_N$ and the set of natural numbers $\{ t \in \mathbb{N} : k \leq t \leq l \}$, where $k,l\in\mathbb{N}$ and $k<l$, is denoted by $\mathbb{N}_{k, l}$.
        Let us define the set of \textit{dates} as $$\mathbf{D}:= \{d_1, d_2, \cdots, d_N \},$$ where $d_{t}$ is $t-1$ days after $d_1$ with $t \in \mathbb{N}_{N} $.

        To formally represent flood waves, we introduce a mapping that returns the corresponding full or restricted time series for a selected station.
        The \textit{time series data for station} $s$ is provided by the mapping $X$ such that
        $$X:\mathbf{S} \rightarrow \left( \mathbb{R} \cup \{ \oslash \} \right)^{N},\; X\left( s \right) =  \{ x_t \left( s \right) \}_{t \in \mathbb{N}_N},$$ where $x_t \left( s \right)$ denotes the water level reading on the date $d_t$ at station $s$, and $\oslash$ represents the missing data. Additionally, we denote the restriction of $X$ to a time interval by
        $$X_{k,l}:\mathbf{S} \rightarrow \left( \mathbb{R} \cup \{ \oslash \} \right)^{|\mathbb{N}_{k,l}|}, \; X_{k,l}\left( s \right) =  \{ x_t \left( s \right) \}_{t \in \mathbb{N}_{k, l}},$$
        which is the time series restricted to the dates between $d_k$ and $d_l$.

        As mentioned before, the data often has gaps in the readings, indicating that, for some reason, no recording was made on that day. In the definition of the mapping $X$, we have considered the notation $\oslash$ representing \texttt{NaN} (or \texttt{n.a.}) values in the programming environment. Since our methodology assumes that data are available for the stations under investigation, we introduce notation for intervals that contain no $\oslash$ values.
        For given $s \in \mathbf{S}$ and $k, l \in \mathbb{N}$ with $k < l$, we say that  $\left(k, l \right)$ is a \textit{valid window}, if
        $$\forall t \in \mathbb{N}_{k, l} : x_t\left( s \right) \neq \oslash .$$    
        
        The altitude of the zero point at each station can change over time due to natural changes in the riverbed, which can cause the measuring tool to be lifted or other effects. In this work, we use \textit{zero-point-corrected} time series, meaning that all water-level readings are consistent with the most recent zero-point altitude. We enable this by adding the altitude difference to the water level readings recorded in a past time interval when the zero point was not equal to the most recent one. When we consider a water level reading, we assume it is zero-point corrected. We will use the water level readings in centimeters, whose accuracy is sufficient for our purposes.
        
        However, we can create a time series of \textit{water level readings in absolute height} using the zero-point-corrected (relative) values and shifting them to their most recent zero-point altitude. This will give us the absolute water level above sea level. This time series is interpreted in meters with two decimal places, the same accuracy as the zero-point-corrected one, which is sufficient for our purposes. More precisely, if we take $s = \left( \sigma, \rho, \nu \right)$ station and consider the (zero point corrected) restricted time series $X_{k,l}\left( s \right) =  \{ x_t \left( s \right) \}_{t \in \mathbb{N}_{k,l}}$, where $\left( k, l \right)$ is a valid window, then we can get the water level readings in absolute height by adding the most recent altitude $\nu$ to each recording, i.e. $$ \left\{ \frac{x_t \left( s \right)}{100} + \nu \right\}_{t \in \mathbb{N}_{k, l}},$$
        since $\nu$ is in meters. This time series enables us to calculate water-surface slope, which is a useful statistic for river control. 
        
        Our goal is to provide a formal representation of flood waves inspired by the approach in \cite{Vagas1982}. For this purpose, we introduce a notation for the "next to" relation between stations, since we want to go from the furthest to the closest measured from the river mouth.
        The relation $\rightsquigarrow$ between two stations $s, \hat{s}\in\mathbf{S}$, $s \neq \hat{s}$ is defined as 
        $$ s \rightsquigarrow \hat{s} \iff \nexists r \in \mathbf{S} \setminus{ \{s, \hat{s} \}}: s \leq r \leq \hat{s} .$$
    
    \subsection{Graph Representation}
        Our goal is to create a more meaningful representation of the available time-series data, and our solution is to construct a directed graph containing the information needed to extract flood waves.
    
        First, we are looking for patterns in the time series with peaking values located at the center of a specified time interval. Since the data is often very noisy, we do not want to consider every minor fluctuation as a peaking.
        Let us consider $X_{k,l}\left( s \right)$ such that $\left( k, l \right)$ is a valid window. We say that the water level reading $x_t\left( s \right)$ is a $\delta$\textit{-peak} for a fix radius of $\delta \in \mathbb{Z}^+$ days if
        \begin{enumerate}
            \item $k\leq t-\delta < t + \delta \leq l$,
            \item $\forall i \in \mathbb{N}_{t-\delta,t-1} : x_i\left( s \right) < x_t\left( s \right)$,
            \item $\forall j \in \mathbb{N}_{t+1,t+\delta} : x_j\left( s \right) \leq  x_t\left( s \right)$.
        \end{enumerate}
        
        As a consequence, if a reading of $x_t$ is considered to be a $\delta$\textit{-peak}, it is a strict maximum relative to the preceding $\delta$ observations and a non-strict maximum relative to the following $\delta$ observations. This will filter out most of the fluctuations, and the larger $\delta$ we use, the fewer $\delta$\textit{-peaks} we get in the search for peakings.
        
        \begin{figure}[H]
            \begin{minipage}[c]{0.45\linewidth}
            \centering
            \includegraphics[width=1\linewidth]{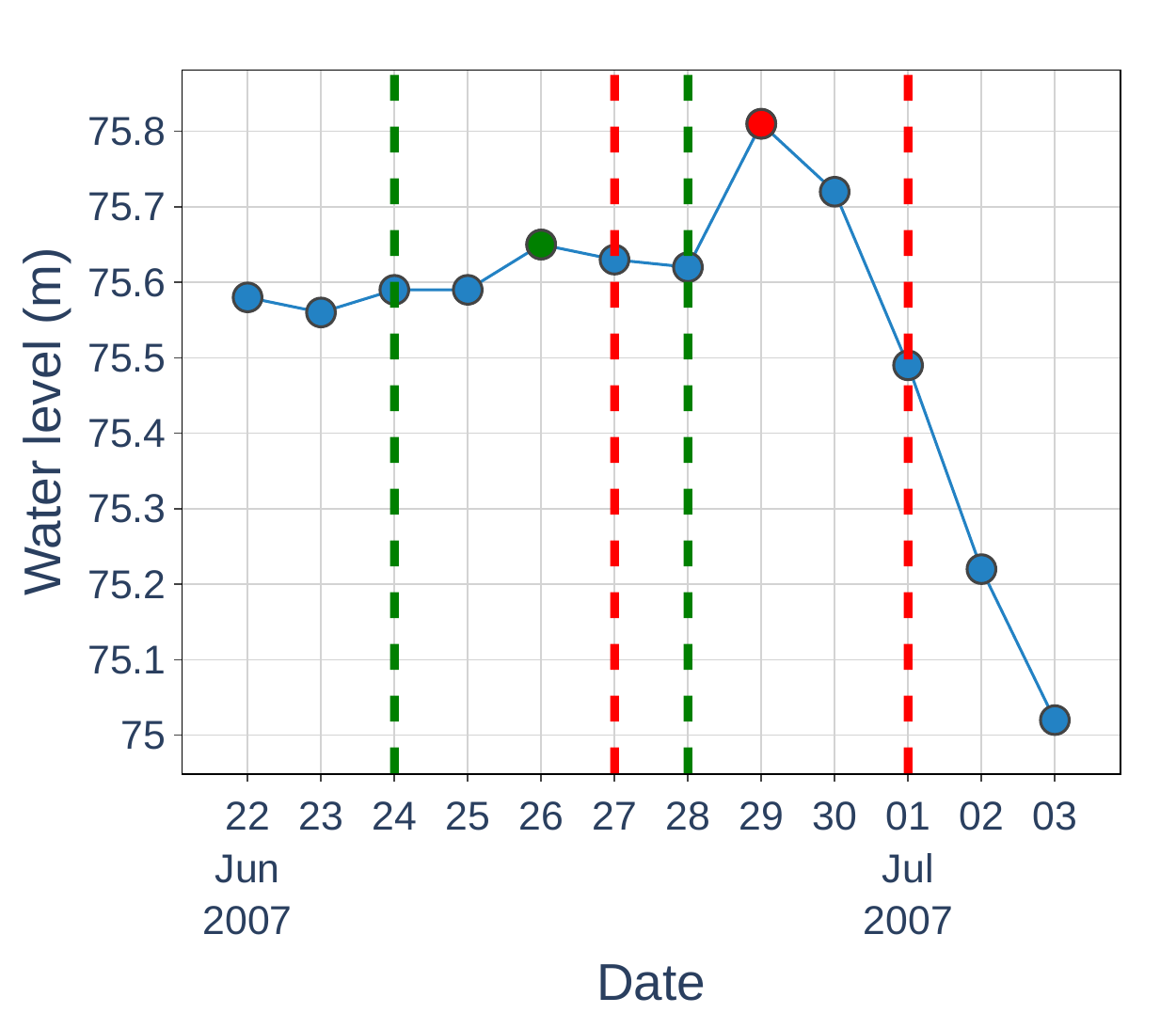}
            
            \end{minipage}
            \hfill
            \begin{minipage}[c]{0.45\linewidth}
            \centering
            \includegraphics[width=1\linewidth]{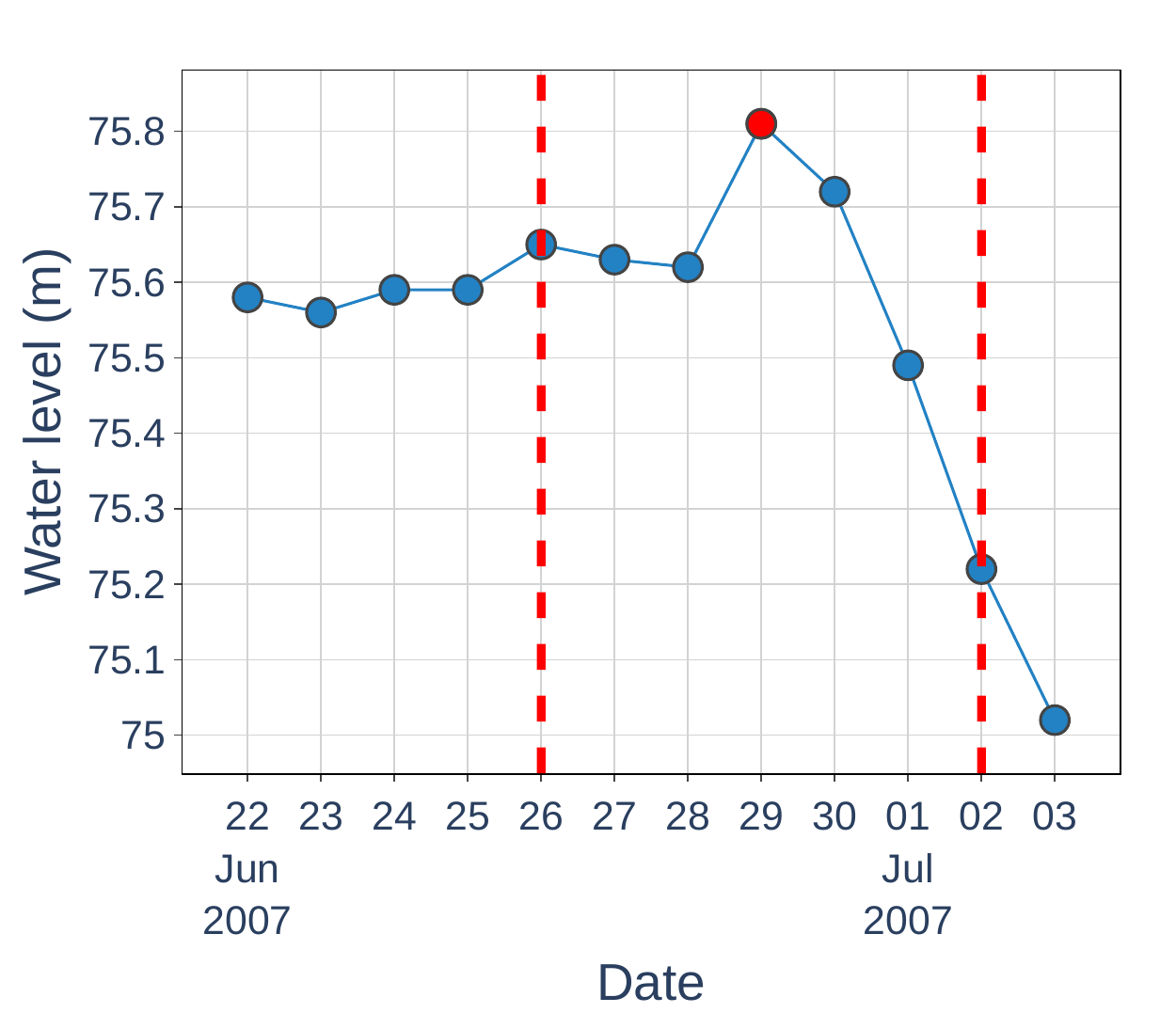}
            \end{minipage}
            \hfill
            \caption{Time series data from time interval 2007-06-22 to 2007-07-03 about the station called \textit{Tiszaug}. On the left, we can see that with $\delta = 2$ we can have these two peaks on this interval because they are not within each other's windows. On the right, we increased $\delta$ to $3$, resulting in only the latter one being considered as a $\delta$\textit{-peak}.}
            \label{fig:plot_d2}
        \end{figure}
        
        Since it is common in our time series that consecutive values are equal, we will refer to this pattern as a \textit{plateau}.
        Let us consider $X_{k, l}\left( s \right)$, where $\left( k, l \right)$ is a valid window. Consider $t \in \mathbb{N}_{k,l} $ and $p \in \mathbb{Z}^+$ such that $k\leq t-1 < t + p \leq l$. There is a \textit{$p$-day-long plateau} at date $d_t$, if we have $p$ consecutive equal values starting from $d_t$, i.e. $$x_{t}\left( s \right) = x_{t+1}\left( s \right) = \cdots = x_{t+p-1}\left( s \right)$$
        and the values around the plateau are different, i.e. $x_{t-1}\left( s \right) \neq x_{t}\left( s \right)$ and $x_{t+p}\left( s \right) \neq x_{t}\left( s \right)$.

\begin{figure}[H]
             \centering
             \includegraphics[width=1\linewidth]{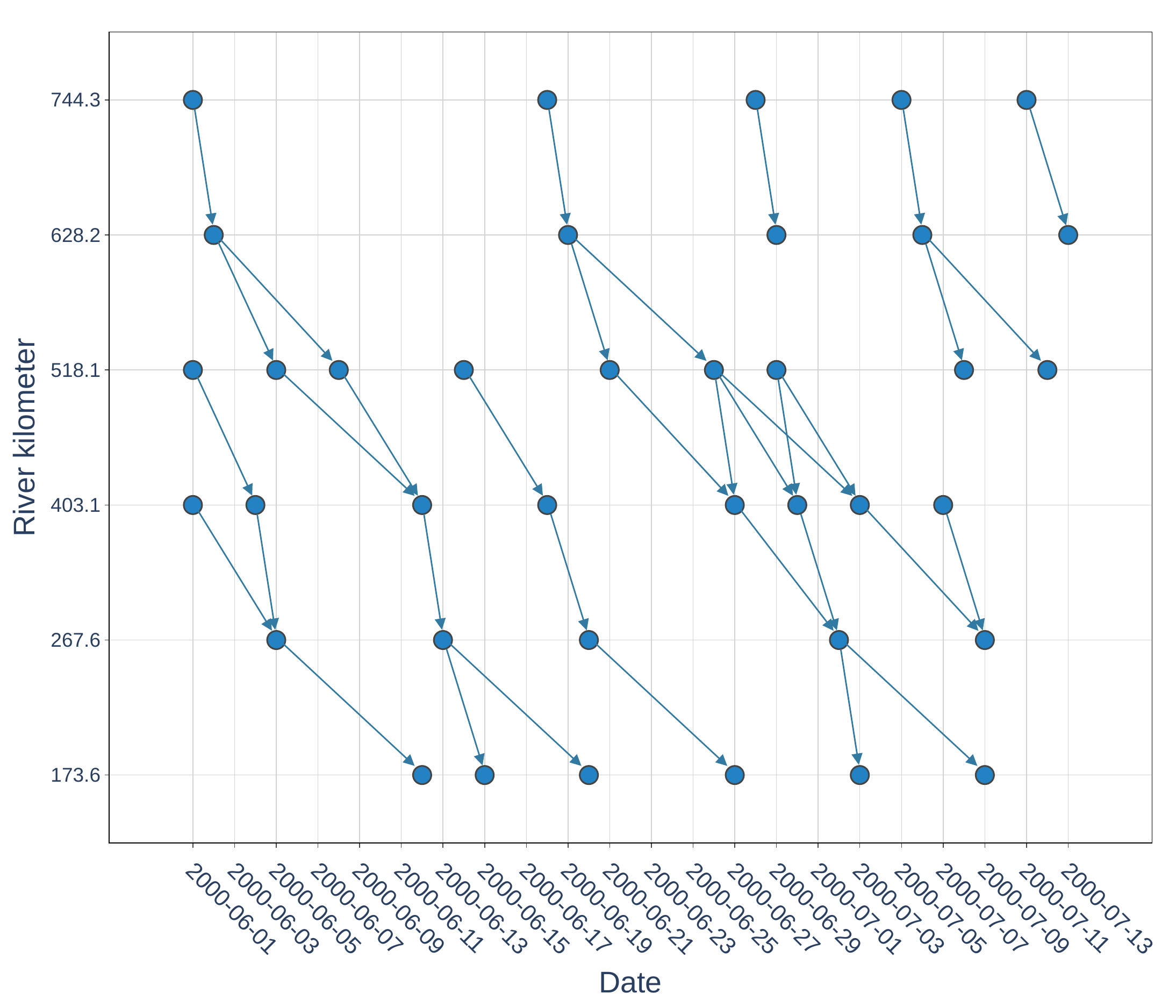}
             \caption{The graph of $\mathbf{G}_{k, l}\left(1, 3, 3 \right)$, where $k$ corresponds to the index of date 2005-09-12, $l$ corresponds to the index of date 2005-10-21. The horizontal and vertical axes indicate the time points and stations, respectively. The vertices can be marked at the grid points naturally from the representation, and the edges are drawn between stations, where the $\rightsquigarrow$ relationship holds.}
             \label{fig:fullg}
        \end{figure}

\begin{figure}[H]
             \centering
             \includegraphics[width=1\linewidth]{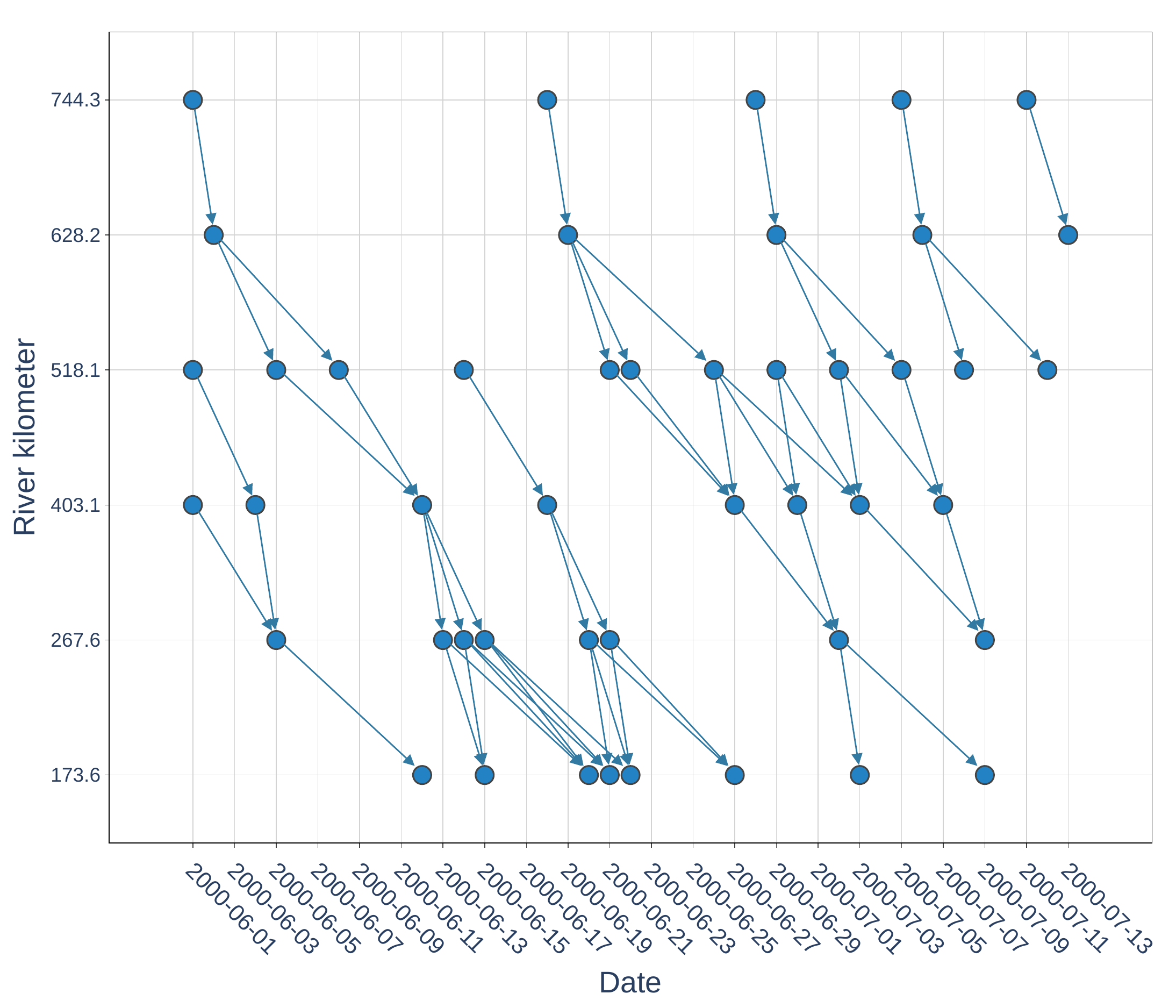}
             \caption{graph of $\mathbf{G}_{k, l}\left(1, 3, 2 \right)$, where $k$ corresponds to the index of date 2005-09-12, $l$ corresponds to the index of date 2005-10-21, if we relaxed the requirements for the previous values to be strictly smaller for $\delta$\textit{-peaks}, so all points of plateaus are considered. We decided not to use this approach, since some key properties of the graph, such as Lemma \ref{distlem} and its consequences, break, leading to more cluttered plots and incorrect results in statistical analysis.}
             \label{fig:fullgplat}
        \end{figure}

        Notice, that the asymmetric definition of $\delta$\textit{-peak}s, implies, that in case of plateaus, only the first element can be considered as a $\delta$\textit{-peak}, since every water level reading in the plateau after $x_t\left( s \right)$ will fail the last part of the definition for the $\delta$\textit{-peak}. This means that the beginning of a plateau is considered a $\delta$\textit{-peak}.
        Fig. \ref{fig:fullg} and Fig. \ref{fig:fullgplat} depict the difference considering each value of a \textit{p}-day-long plateau as a $\delta$\textit{-peak} would make.
        
        Before moving on, we can derive another useful consequence from the definition of $\delta$\textit{-peak}s.
   
        \begin{lemma}\label{distlem}
            Consider a station $s$, a valid window  $\left(k, l \right)$, and the corresponding time series data $X_{k, l}\left(s \right)$. If $x_t\left( s \right)$ and $x_{\tau}\left( s \right)$ are both considered as $\delta$\textit{-peak}s at station $s$ and $t \neq \tau$, then $ |t - \tau | > \delta$.
        \end{lemma}
        
        Consequently, peaks are separated from each other by the radius $\delta$. This can be seen in Fig. \ref{fig:plot_d2}, where increasing $\delta$ by one means that the first peak found in the figure on the left is no longer considered a peak on the right-hand side plot. 
        
        We want to represent the $\delta$\textit{-peaks} with the vertices of the graph, then place the graph in a coordinate grid. We have already prepared all the notation to introduce the set of vertices of the graph.
        Let us fix a radius $\delta \in \mathbb{Z}^+$ and a valid window $\left( k, l \right)$. We define the \textit{set of vertices} as
        $$\mathbf{V}_{k, l}\left( \delta \right) \coloneqq \{(d_t, s): s \in \mathbf{S}, t\in\mathbb{N}_{k+\delta, l-\delta} \text{ and } x_t\left( s \right) \in X_{k, l}\left(s \right) \text{ is a } \delta\textit{-peak}\} .$$
        \newline
        Additionally, if we consider a vertex $v = \left( d_t, s \right) $, then we will use the following notations 
        \begin{itemize}
            \item $\mathrm{dt}\left( v \right)$  for referring to $t$ (the index of date $d_t$),
            \item $\mathrm{s}\left( v \right)$ to obtain the associated station $s$.
        \end{itemize}
        
        An edge drawn between two vertices means the propagation of a water level peaking for us. More precisely, we give conditions for the case when we consider a connection between two peakings.
        Let us fix a radius $\delta \in \mathbb{N}$ and the integers $\alpha, \beta \in \mathbb{Z}^+$ with $\alpha < \beta$. We define the \textit{set of edges} $\mathbf{E}_{k,l}\left(\alpha, \beta, \delta \right) \subseteq \mathbf{V}_{k, l}\left( \delta \right) \times \mathbf{V}_{k, l}\left( \delta \right)$ as
        $$ \mathbf{E}_{k,l}\left(\alpha, \beta, \delta \right)\coloneqq  \left\{  \left( u, v \right)  : 
           \mathrm{s}\left( u \right) \rightsquigarrow \mathrm{s}\left( v \right) \text{ and}  \\
           \;\alpha \leq \mathrm{dt}\left( v \right) - \mathrm{dt}\left( u \right) \leq \beta
        \right\}.$$
        Here we consider the parameter $\alpha > 0$, which forces the propagation of a peaking to require time (strictly positive parameter), and $\beta$ sets an upper bound on how much time might pass for the peaking to reach the next station.
        
        From the previously introduced sets of vertices and edges, we can construct a directed graph, which we can naturally visualize in a coordinate grid from the concept of vertices.
        The $x$ coordinate will be given by the date, and the stations will give the $y$ coordinate with respect to the above-defined ordering. (This results in the $y$ axis being imagined as the Tisza River straightened.)
        Let us assume a radius $\delta \in \mathbb{N}$ and the integers $\alpha, \beta \in \mathbb{Z}^+$, $\alpha < \beta$ and a valid window $\left(k, l \right)$. Let us define the following directed graph: 
        $$ \mathbf{G}_{k, l}\left(\alpha, \beta, \delta \right)  \coloneqq \left( \mathbf{V}_{k, l}\left( \delta \right), \mathbf{E}_{k,l}\left(\alpha, \beta, \delta \right) \right). $$
        As shown in the notation, we construct this graph over a specific time interval, which may span decades of data. An example of such a graph on a grid is shown in Fig. \ref{fig:fullg}.
        
        Let us consider the directed graph $G=\left(V, E \right)$.
        The in-degree of $v \in V$ is the number of inbound edges to $v$, denoted by
        $\mathrm{deg}^{-} \left( v \right)$.
        The out-degree of $v \in V$ is the number of outbound edges from $v$, denoted by
        $\mathrm{deg}^{+} \left( v \right)$.
        
        With the following two theorems, we characterize the directed graph $\mathbf{G}_{k, l}\left(\alpha,  \beta, \delta \right)$. The parameters of the graph are in close relationship with each other and have very defined effects on the in-degree and out-degree of any vertex from $\mathbf{V}_{k, l}\left( \delta \right)$. 
        
        \begin{theorem}\label{outdeg}
            Consider the directed graph $\mathbf{G}_{k, l}\left(\alpha,  \beta, \delta \right)$. For the out-degree of any vertex $v \in \mathbf{V}_{k, l}\left( \delta \right)$: $$ \mathrm{deg}^{+} \left( v \right) \leq \floor*{\dfrac{\beta - \alpha}{\delta + 1}} + 1 $$ holds.
        \end{theorem}
        
        This property of the graph is symmetric in the sense that it is also an upper limit for the in-degree of any vertex in $\mathbf{V}_{k, l}\left( \delta \right)$.
        
        \begin{theorem}\label{indeg}
            Consider the directed graph $\mathbf{G}_{k, l}\left(\alpha, \beta, \delta \right)$. For the in-degree of any vertex $v \in \mathbf{V}_{k, l}\left( \delta \right)$: $$ \mathrm{deg}^{-} \left( v \right) \leq \floor*{\dfrac{\beta - \alpha}{\delta + 1}} + 1 $$ holds.
        \end{theorem}
    
        After the graph is constructed, we want to analyze its components.
        Let us consider two stations, $s$ and $s'$. A \textit{characteristic path} in $\mathbf{G}_{k, l}\left(\alpha, \beta, \delta \right)$ between $s$ and $s'$ is a directed path $p$, i.e. sequence of vertices, $p = \left( u_1, u_2, \dots, u_n \right)$, such that $\mathrm{s}\left( u_1 \right) = s$, $\mathrm{s}\left( u_n \right) = s'$ and any neighbouring vertices have subsequent stations, such as $ \mathrm{s}\left( u_j \right)\rightsquigarrow \mathrm{s}\left( u_{j+1} \right)$ for all $j \in \mathbb{N}_{n-1}$.
    
        \begin{lemma}
            Let $s, s' \in \mathbf{S}$, $s \neq s'$. Any directed path in $\mathbf{G}_{k, l}\left(\alpha, \beta, \delta \right)$ between the stations $s$ and $s'$ is a characteristic path.
        \end{lemma}
        
        \begin{proof}
            Notice that we only have an edge pointing from $u$ to $v$ if $\mathrm{s}\left( u \right)\rightsquigarrow \mathrm{s}\left( v \right)$, thus $v$ corresponds to the subsequent station. This implies that no edges are pointing "backwards", meaning edges are following the direction of the river, i.e. if we take a path $\left( u_1, u_2, \dots, u_n \right)$, then $$\mathrm{s}\left( u_{1} \right)\rightsquigarrow \mathrm{s}\left( u_{2} \right), \mathrm{s}\left( u_{2} \right)\rightsquigarrow \mathrm{s}\left( u_{3} \right), \cdots, \mathrm{s}\left( u_{n-1} \right)\rightsquigarrow \mathrm{s}\left( u_{n} \right)$$ holds.
        \end{proof}
        
        As a consequence, any directed path in $\mathbf{G}_{k, l}\left( \alpha, \beta, \delta \right)$ can only have a maximum length of $K-1$, where $K$ is the number of stations used. 
        
        In the area of directed graphs, directed acyclic graphs play an important role, and the previous properties imply that the graph constructed above belongs to this class.
        
        \begin{theorem}\label{dag}
                The graph $\mathbf{G}_{k, l}\left(\alpha, \beta, \delta \right)$ is a directed acyclic graph.
        \end{theorem}
            
        A \textit{characteristic graph} is a weakly connected component of $\mathbf{G}_{k, l}\left(\alpha, \beta, \delta \right)$.
        \begin{figure}[H]
        	\begin{minipage}[c]{0.45\linewidth}
                \centering
                \includegraphics[width=1\linewidth]{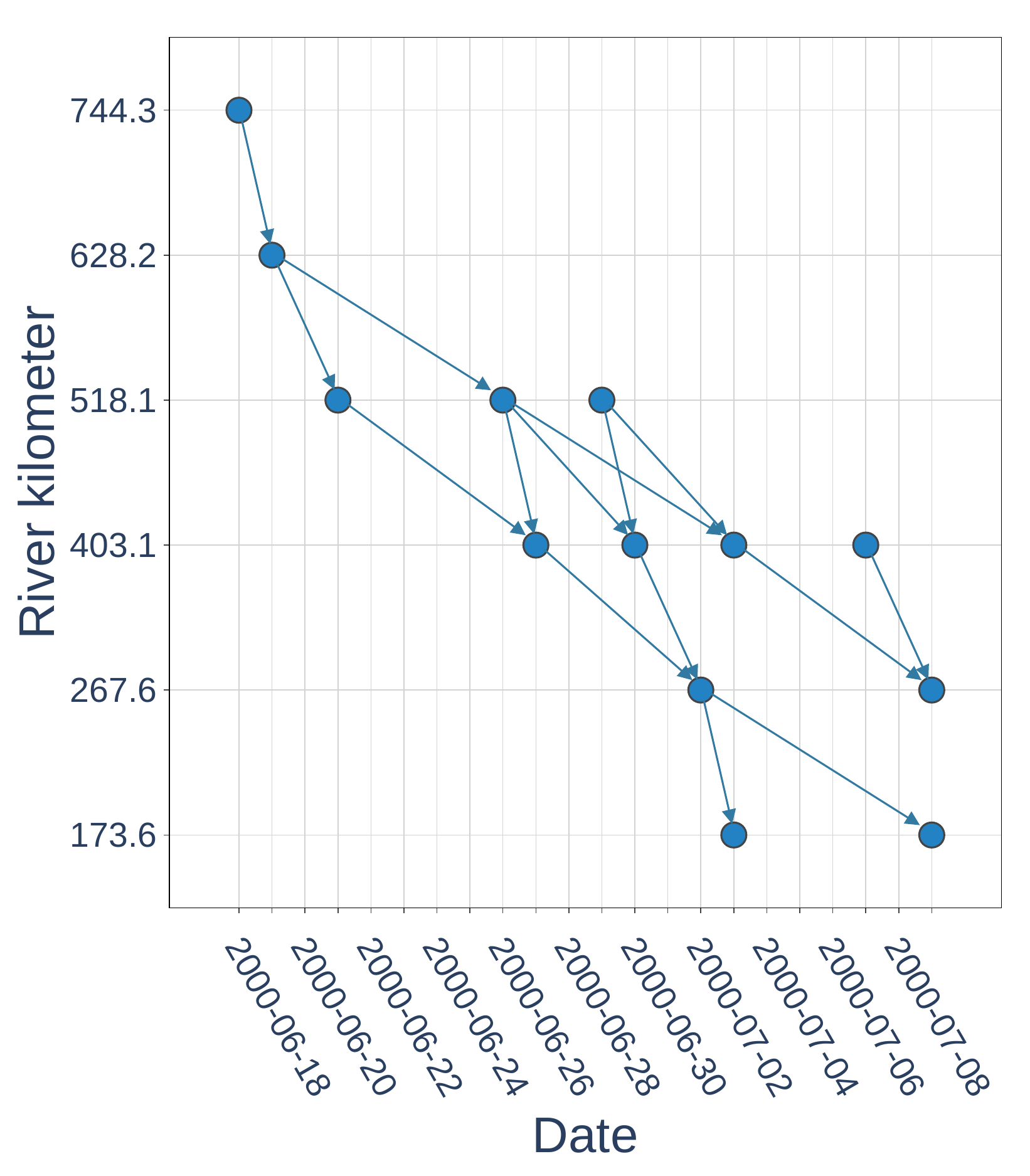}
                    
                \end{minipage}
                \hfill
            \begin{minipage}[c]{0.45\linewidth}
                \centering
                \includegraphics[width=1\linewidth]{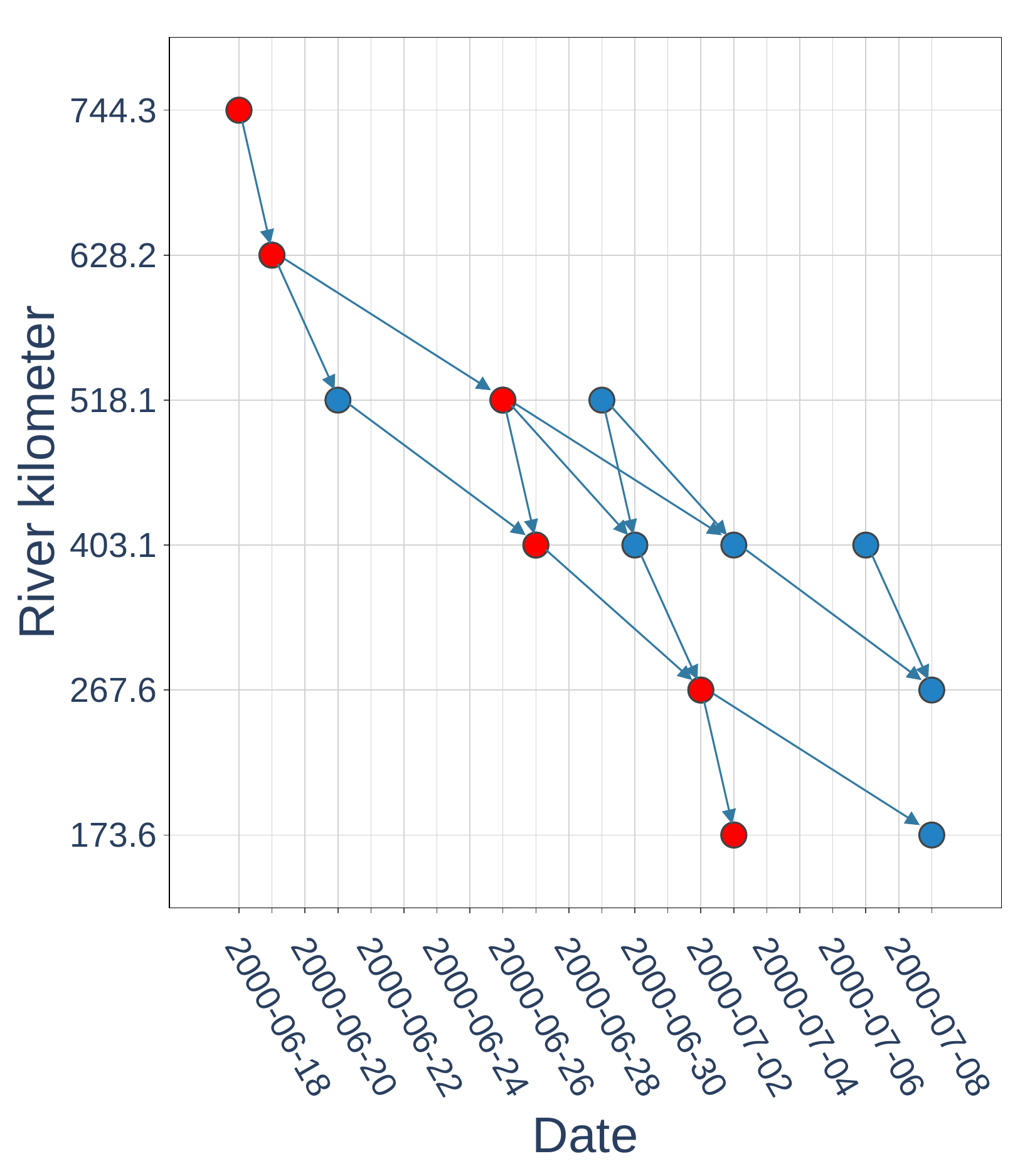}
                        
            \end{minipage}
            \caption{This is a subgraph of $\mathbf{G}_{k, l}\left(1, 3, 2 \right)$, where $k$ corresponds to the index of date 2005-09-12, $l$ corresponds to the index of date 2005-09-26. On the left, we can see a characteristic graph, and on the right, a characteristic path $p$ marked in red.}
            \label{fig:chargraph}
            \label{fig:charpath}
            \hfill
        \end{figure}
        Clearly, the path $p$ in Fig. \ref{fig:charpath} is not the only characteristic path connecting the top and bottom vertices; we will address this phenomenon in the next chapter.
        This graph is suitable for analyzing the global effects on the river. Still, it is better suited to a shorter time interval, since it may contain many intersecting characteristic paths from different source vertices. 

    \subsection{Flood Waves and Statistical Analysis}
    \label{section:graph_repr}
        We want to answer questions about the Tisza River's behavior during flood waves using the previously discussed graph representation. More specifically, we will analyze the number of flood waves and the average propagation time over a specified time interval for different parameter settings.
    
        \begin{figure}[H]
             \centering
             \includegraphics[width=1\linewidth]{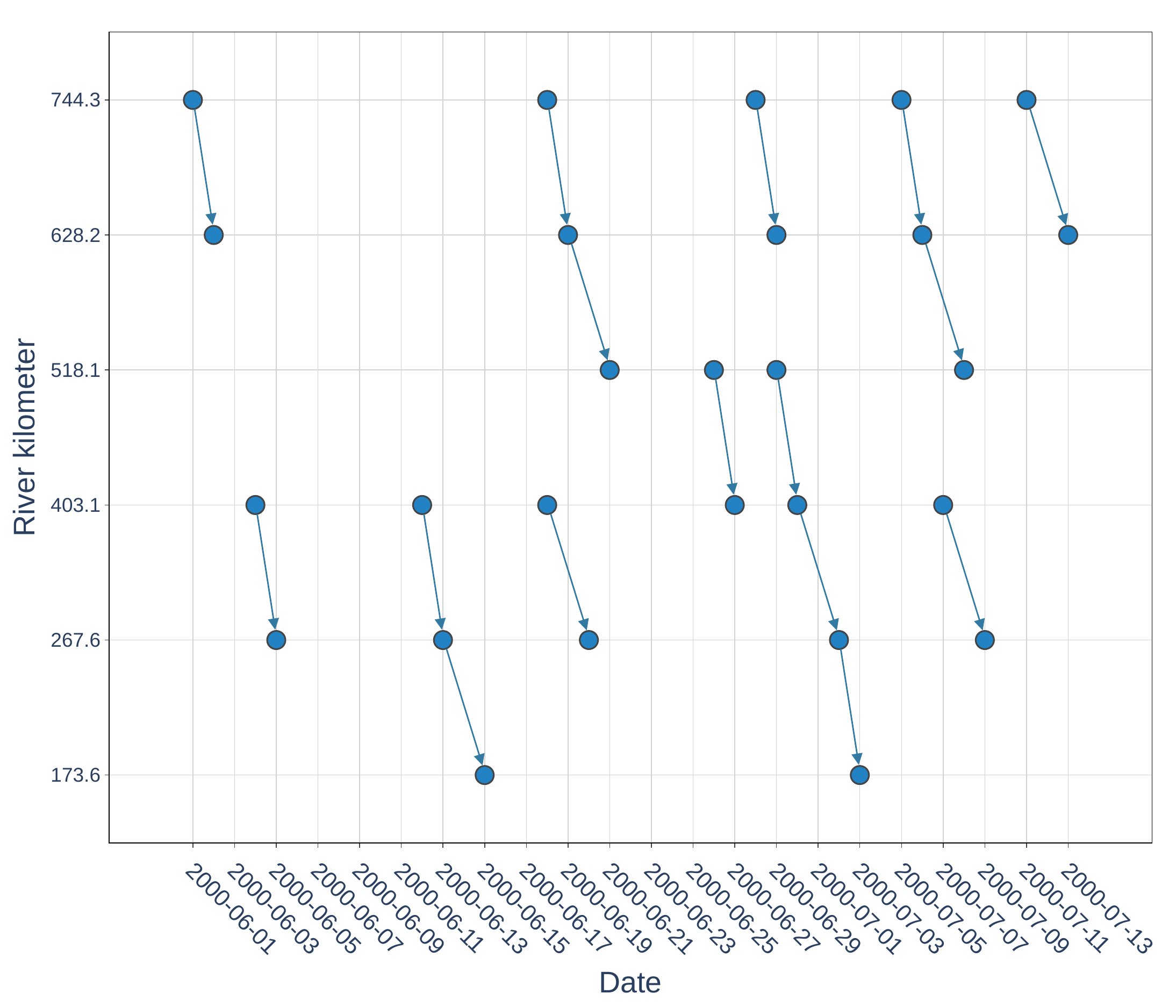}
             \caption{Graph of $\mathbf{G}_{k, l}\left(1, 2, 2 \right)$, where $k$ corresponds to the index of date 2005-09-12, $l$ corresponds to the index of date 2005-10-21. Since $\beta - \alpha < \delta + 1$, we can only have one in- and one outbound edge at most. It significantly restricts the graph shown in Fig. \ref{fig:fullg}. Similar parametrizations produce this simple structure, which can be handled and investigated easily, but excludes many exotic behaviors; thus, we cannot reduce the investigation for these types of parameter settings.}
             \label{fig:nocrossg}
        \end{figure}
        
        First, we clarify what we mean by a flood wave. In our consideration, a flood wave between $s$ and $\hat{s}$ stations will be related to a subgraph of a given characteristic graph that has vertices at both $s$ and $\hat{s}$. If we take a look at Fig. \ref{fig:chargraph}, we can see that there are vertices that have the same parent vertex due to $\beta - \alpha \geq \delta + 1$ derived from Theorems \ref{outdeg} and \ref{indeg}. 
        This phenomenon, when we get multiple in- or outbound edges at some vertices of a characteristic graph, will be referred to in the future as \textit{cross-linking}. 
        
        Clearly, if $\beta - \alpha \geq \delta + 1$ then we can have cross-linking (see Fig.\ref{fig:fullg}); otherwise, if $\beta - \alpha < \delta + 1$, then we cannot have cross-linking, as depicted by Fig. \ref{fig:nocrossg}. 
        We want to consider all vertices within a time interval that correspond to a source station $s$, and for each vertex, count the reachable vertices that correspond to a destination station $\hat{s}$. However, we need to handle cases where multiple paths connect the same source and destination vertices.
        Let us consider the stations $s$, $\hat{s}\in\mathbf{S}$ and a characteristic graph $C=\left( V, E \right) \subseteq \mathbf{G}_{k, l}\left(\alpha, \beta, \delta \right)$. The \textit{set of} $(s, \hat{s})$\textit{-restricted characteristic paths} in $C$ is
        $$ \mathrm{P}\left( C |s, \hat{s} \right) \coloneqq 
            \left\{ p \subseteq C\ \middle\vert \begin{array}{l}
                p \text{ is a characteristic path }\\
                \mathrm{s}\left( v_{\textrm{src}}(p) \right) = s \text{ and } \mathrm{s}\left( v_{\textrm{dst}}(p) \right) = \hat{s}
              \end{array}\right\},$$
        where $v_{\textrm{src}}(p)$ and $v_{\textrm{dst}}(p)$ are the source and destination vertices of $p$, respectively. We denote the set of the sets of $(s, \hat{s})$-restricted characteristic paths for all characteristic graphs $C \subseteq\mathbf{G}_{k, l}\left(\alpha, \beta, \delta \right)$ by $\mathbf{P}\left( s, \hat{s} \right)$, i.e.
        
        $$  \mathbf{P}\left( s, \hat{s} \right)  \coloneqq \{ \mathrm{P}\left( C |s, \hat{s} \right): C \text{ is a characteristic graph in } \mathbf{G}_{k, l}\left(\alpha, \beta, \delta \right)\}.$$
        
        Notice, that $\mathrm{P}\left( C |s, \hat{s} \right)$ denotes a set of characteristic paths in the characteristic graph $C$, which contains one vertex correspond to station $s$ and another to $\hat{s}$, and $\mathbf{P}\left( s, \hat{s} \right)$ contains all such sets considering $\mathbf{G}_{k, l}\left(\alpha, \beta, \delta \right)$.
        
        A flood wave is assumed not only as a characteristic path (as multiple paths can connect the same pair of vertices), but we also need further concepts to define a flood wave precisely.
        Let us consider characteristic paths $p, \hat{p} \in \mathrm{P}\left( C |s, \hat{s} \right)$, where $p = \left( v_1, v_2, \dots , v_n \right) $ and $\hat{p} = \left( \hat{v}_1, \hat{v}_2, \dots , \hat{v}_n \right)$. We say that 
        $$ p \sim \hat{p} \iff v_1 = \hat{v}_1 \text{ and } v_n = \hat{v}_n. $$
        Note that this is an equivalence relation, since it is symmetric, reflexive, and transitive.
        Furthermore, we will denote by
        \begin{itemize}
            \item $\equivclass{\mathrm{P}\left( C |s, \hat{s} \right)}$, the quotient set of $\mathrm{P}\left( C |s, \hat{s} \right)$ (this set contains the equivalence classes partitioned by the relation $\sim$),
            \item $F_{u,v}$, the class of a given characteristic path  $p= \left( u, \dots , v \right)$ in $\equivclass{\mathrm{P}\left( C |s, \hat{s} \right)}$.
        \end{itemize}
        
        Let us assume an element $F_{u,v}$ from the quotient set $\equivclass{\mathrm{P}\left( C |s, \hat{s} \right)}$. We call this element a \textit{flood wave} between stations $s$ and $\hat{s}$.
        Let us consider the directed graph $\mathbf{G}_{k, l}\left(\alpha, \beta, \delta \right)$ and stations $s, \hat{s}\in\mathbf{S}$ with $s\neq \hat{s}$. We say that (for the time interval defined by the dates $d_k$ and $d_l$) the \textit{number of flood waves between stations} $s$ \textit{and} $\hat{s}$ is  
        $$\sum_{\mathrm{P}\left( C |s, \hat{s} \right) \in  \mathbf{P}\left( s, \hat{s} \right) } | \equivclass{\mathrm{P}\left( C |s, \hat{s} \right)}  |.$$
        
        Clearly, we can correctly count the source-destination vertex pairs with this definition, since we will not count multiple paths between the same pair more than once. 
        As mentioned before in the case of cross-linking, we get a large number of flood waves if the $\delta$\textit{-peaks} are really densely located (which we can achieve with $\delta = 1$) or if the size of the continuation window $\beta - \alpha$ is too big (see Fig. \ref{fig:chargraph}). Notice that the smaller the radius for the $\delta$\textit{-peaks}, the larger the number of flood waves is, which is aligned with the expectations.
        
        As we discussed in the introduction, the propagation time of flood waves could be another useful metric for river control. We are looking for the average time (in days) it took for the flood wave to get from the station $s$ to the station $\hat{s}$. Applying the previously introduced concepts, for each set $P$ in $\mathbf{P}\left( s, \hat{s} \right)$, we can average the time differences between vertices corresponding to station $\hat{s}$ and $s$ for each equivalence class in $\equivclass{P}$.
        Let us consider a valid window $(k,l)$, integers $\alpha, \beta, \delta \in \mathbb{Z}^+$ and the corresponding directed graph $\mathbf{G}_{k, l}\left(\alpha, \beta, \delta \right)$ . We say that \textit{average propagation time} of flood waves between $s$ and $\hat{s}$ stations in $\mathbf{G}_{k, l}\left(\alpha, \beta, \delta \right)$ is
        $$ \dfrac{1}{| \mathcal{P}\left( s, \hat{s} \right) |} 
        \sum_{P \in 
        \mathbf{P}\left( s, \hat{s} \right)}
        \left(
        \sum_{F_{u,v} \in \equivclass{P}} (\mathrm{dt} \left( v \right) - \mathrm{dt} \left( u \right)) 
        \right),$$
        where $\mathrm{s} \left( u \right) = s$ and  $\mathrm{s} \left( v \right) = \hat{s}$ and $$\mathcal{P}\left( s, \hat{s} \right) = \bigcup_{
        P \in  \mathbf{P}\left( s, \hat{s} \right)}
        \equivclass{P}.$$
    
        Clearly, the previous definition counts each flood wave only once in the averaging. Furthermore, from the definition for the edges of $\mathbf{G}_{k, l}\left(\alpha, \beta, \delta \right)$, each term in the sum is at least $\alpha > 0$.

    \subsection{Graph reduction}
        The visual inspection of a graph plotted over a longer time interval can be very complicated, since the image will be too dense for simple investigation. Furthermore, it is often necessary to examine the river at a higher level of aggregation, for instance, at the level of predefined river sections. The following construction was developed to address these issues; it reduces the previously generated graph so that the information we aim to extract is not lost, while significantly reducing the number of vertices and edges. Thus, for the stations we specify, the number of flood waves passing between them and their propagation times — using the calculation adapted to the new approach — will be the same, all represented by a much sparser graph. If our specified stations are located at the boundary points of river sections, then the resulting edges represent the flood waves passing through the given section.
    
        Now, the reduction is applied to the graph $\mathbf{G}_{k, l}\left(\alpha, \beta, \delta \right)$ with respect to a given set of vertices $\mathbf{M} \subseteq \mathbf{S}$. The new set of vertices is a subset of the original set $V_{k,l}(\delta)$, but a new rule is applied for creating edges. The ordering defined on $\mathbf{S}$ naturally works on the set of stations $\mathbf{M}$, but before we specify this further, we have the precedence relation restricted to $\mathbf{M}$.
        For stations $m, \hat{m} \in \mathbf{M}$, where $m \neq \hat{m}$, the relation $\rightsquigarrow_{\mathbf{M}}$ is defined as 
        $$ m \rightsquigarrow_{\mathbf{M}} \hat{m} \iff \nexists r \in \mathbf{M} \setminus{ \{m, \hat{m} \}}: m \leq r \leq \hat{m}.$$
        Now we can consider the new edge formation for the set of stations $\mathbf{M}$. Let's consider the graph $\mathbf{G}_{k, l}\left(\alpha, \beta, \delta \right)$ and the set of stations $\mathbf{M} \subseteq \mathbf{S}$, then
        $$ V_{\delta} \left( \mathbf{M} \right) \coloneqq \left\{ u \middle\vert u \in \mathbf{V}_{k, l}\left( \delta \right), \mathrm{s}\left( u \right) \in \mathbf{M} \right\},$$
        and the edge set is
        $$ E_{\alpha, \beta}\left( \mathbf{M} \right) \coloneqq \left\{ (u, v)\ \middle\vert 
        \begin{array}{l} 
            \mathrm{s}\left( u \right) \rightsquigarrow_{\mathbf{M}} \mathrm{s}\left( v \right) \text{ and } F_{u,v} \in \mathcal{P}\left( \mathrm{s} \left ( u \right), \mathrm{s} \left ( v \right) \right)\\
        \end{array}\right\}.$$
        In the following, we drop the vertices from $V_{\delta} \left( \mathbf{M} \right)$ for which the in-degree and out-degree are zeros, i.e. we keep those vertices for which there exists a $v \in \mathbf{V}_{k, l}\left( \delta \right),$ $  \mathrm{s}\left( v \right) \in \mathbf{M}$ such that one of the following satisfies:
        \begin{enumerate}             
            \item $\exists F_{u,v} \in \mathcal{P}\left( \mathrm{s} \left ( u \right), \mathrm{s} \left ( v \right) \right) \text{ such that } \mathrm{s}\left( u \right) \rightsquigarrow_{\mathbf{M}} \mathrm{s}\left( v \right)$
            \item $\exists F_{v,u} \in \mathcal{P}\left( \mathrm{s} \left ( v \right), \mathrm{s} \left ( u \right) \right) \text{ such that } \mathrm{s}\left( v \right) \rightsquigarrow_{\mathbf{M}} \mathrm{s}\left( u \right)$.
        \end{enumerate}
        From these assumptions, the graph $\mathbf{R}_{k, l}\left( V_{\delta} \left( \mathbf{M} \right), E_{\alpha, \beta}\left( \mathbf{M} \right)\right)$ is called the \textit{reduction of $\mathbf{G}_{k, l}\left(\alpha, \beta, \delta \right)$ w.r.t. the set $\mathbf{M}$}.

\section{Results}

    The purpose of this section is to present the operation and practical outputs of the graph-based flood-wave tracking approach. The analysis is primarily methodological: rather than providing a comprehensive hydrological explanation of flood-wave behaviour along the Tisza River, it demonstrates how multi-station water-level time series can be transformed into a formal, reproducible, and quantitatively analysable graph representation.

    Throughout this section, the term \textit{flood wave} refers to the graph-defined mathematical object introduced in Section~\ref{section:graph_repr}. Accordingly, a flood wave represents a temporally plausible association between upstream and downstream water-level peaks satisfying the conditions imposed by the parameters $\alpha$, $\beta$, and $\delta$. Such an association should not, by itself, be interpreted as an independently verified hydrodynamic event, but rather as a formal structure derived from the water-level records by the proposed algorithm.

    The resulting graph is not merely a visualization tool, but a data structure from which flood-wave propagation patterns can be identified and quantified. Instead of considering peaks independently at individual gauging stations, the graph represents their possible longitudinal relationships across the monitoring network. Ambiguous peak associations are retained rather than resolved by forcing a unique downstream connection, allowing branching and cross-linking structures to remain explicitly represented.

    \subsection{River segment-level metrics}

        The six-station configuration defines five consecutive river sections along the investigated Hungarian reach of the Tisza: Tiszabecs--Záhony, Záhony--Tiszalök, Tiszalök--Kisköre, Kisköre--Tiszaug, and Tiszaug--Szeged. The same graph-based rules were applied to each section, allowing comparable indicators to be derived along the complete Tiszabecs--Szeged station sequence.

        For each river section, the analysis provides the number of graph-defined flood waves, the average peak-to-peak propagation time, and the apparent peak-to-peak propagation speed calculated from the river-kilometre distance and the corresponding propagation time. The resulting section-scale metrics are summarised in Table~\ref{tab:section_metrics}.

        \begin{table}[pos=H]
            \centering
            \caption{Graph-derived flood-wave metrics for the five investigated river sections of the Tisza River between 1980 and 2019.}
            \label{tab:section_metrics}
            \begin{tabular}{lccc}
                \hline
                \textbf{River section} &
                \textbf{Flood waves} &
                \textbf{Mean propagation time} &
                \textbf{Apparent propagation speed} \\
                &
                &
                \textbf{(days)} &
                \textbf{(km day$^{-1}$)} \\
                \hline
                Tiszabecs--Záhony   & 1607 & 2.65 & 70.31 \\
                Záhony--Tiszalök    & 1316 & 4.09 & 39.02 \\
                Tiszalök--Kisköre   & 1615 & 3.89 & 43.11 \\
                Kisköre--Tiszaug    & 1153 & 2.74 & 83.09 \\
                Tiszaug--Szeged     & 630  & 3.26 & 52.43 \\
                \hline
            \end{tabular}
        \end{table}
        
        The results show substantial differences among the five river sections. The highest number of graph-defined flood waves was identified between Tiszalök and Kisköre, whereas the lowest number occurred between Tiszaug and Szeged. Mean peak-to-peak propagation times ranged from approximately 2.65 to 4.09 days. The shortest mean propagation time occurred along the Tiszabecs--Záhony section, while the longest was observed between Záhony and Tiszalök. Apparent propagation speeds ranged from approximately 39.0 to 83.1~km~day$^{-1}$, with the highest value obtained for the Kisköre--Tiszaug section.
        
        It is important to note that the apparent propagation speed should not be interpreted as hydraulic flow velocity. It is a graph-derived indicator based on the temporal displacement between detected water-level peaks and the river-kilometre distance between the corresponding stations.

    \subsection{Annual averages}

\begin{figure}[H]
            \centering
            \includegraphics[width=1\linewidth]{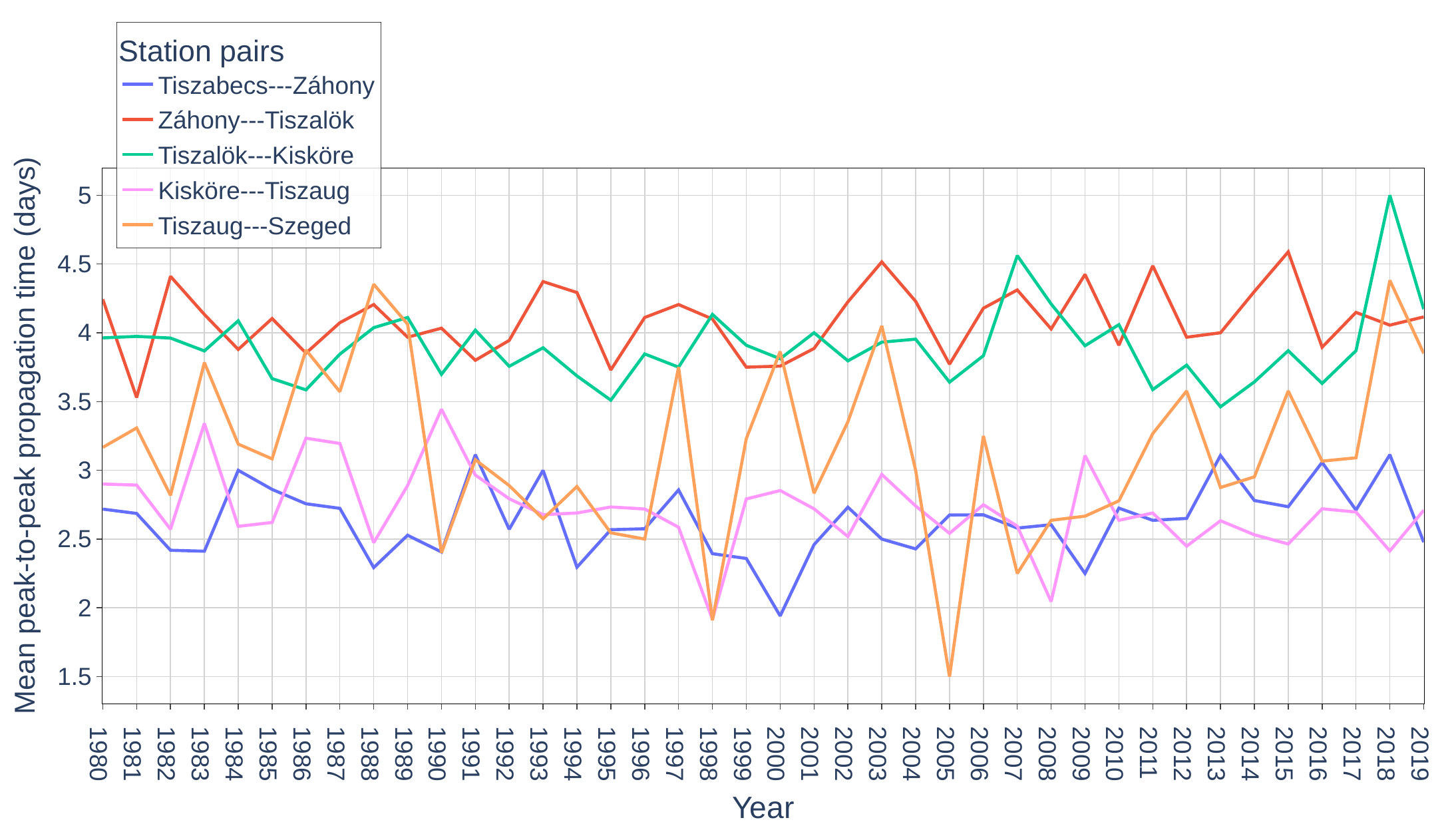}
            \caption{Annual average peak-to-peak propagation times for the five investigated sections of the Tisza River between 1980 and 2019. The values represent the average time lag between graph-associated source and target peaks for the Tiszabecs--Záhony, Záhony--Tiszalök, Tiszalök--Kisköre, Kisköre--Tiszaug, and Tiszaug--Szeged sections.}
            \label{fig:fw_prop_stat_y}
        \end{figure}

        The annual average peak-to-peak propagation times for the five consecutive river sections are shown in Figure~\ref{fig:fw_prop_stat_y}.
        
        Figure~\ref{fig:fw_prop_stat_y} shows clear differences in the characteristic propagation-time ranges of the five river sections. The Tiszabecs--Záhony section generally exhibits average propagation times of approximately 2.5--3 days, whereas the Záhony--Tiszalök and Tiszalök--Kisköre sections are typically characterised by longer values of around 4 days. The Kisköre--Tiszaug section generally shows shorter propagation times, mostly between approximately 2.5 and 3 days. The Tiszaug--Szeged section displays greater interannual variability, with several years showing markedly shorter or longer propagation times than the long-term range of the section.
        
        These annual series demonstrate that the same graph-based procedure can generate comparable section-scale temporal indicators along the full investigated station sequence. They also make it possible to identify years in which the average peak-to-peak propagation time of a particular section deviates from its typical range.
        
        The values shown in Figure~\ref{fig:fw_prop_stat_y} represent peak-to-peak propagation times rather than hydrodynamic velocities. They quantify the temporal relationship between water-level peaks associated by the graph within each pair of section boundaries.
        
\begin{figure}[H]
            \centering
            \includegraphics[width=1\linewidth]{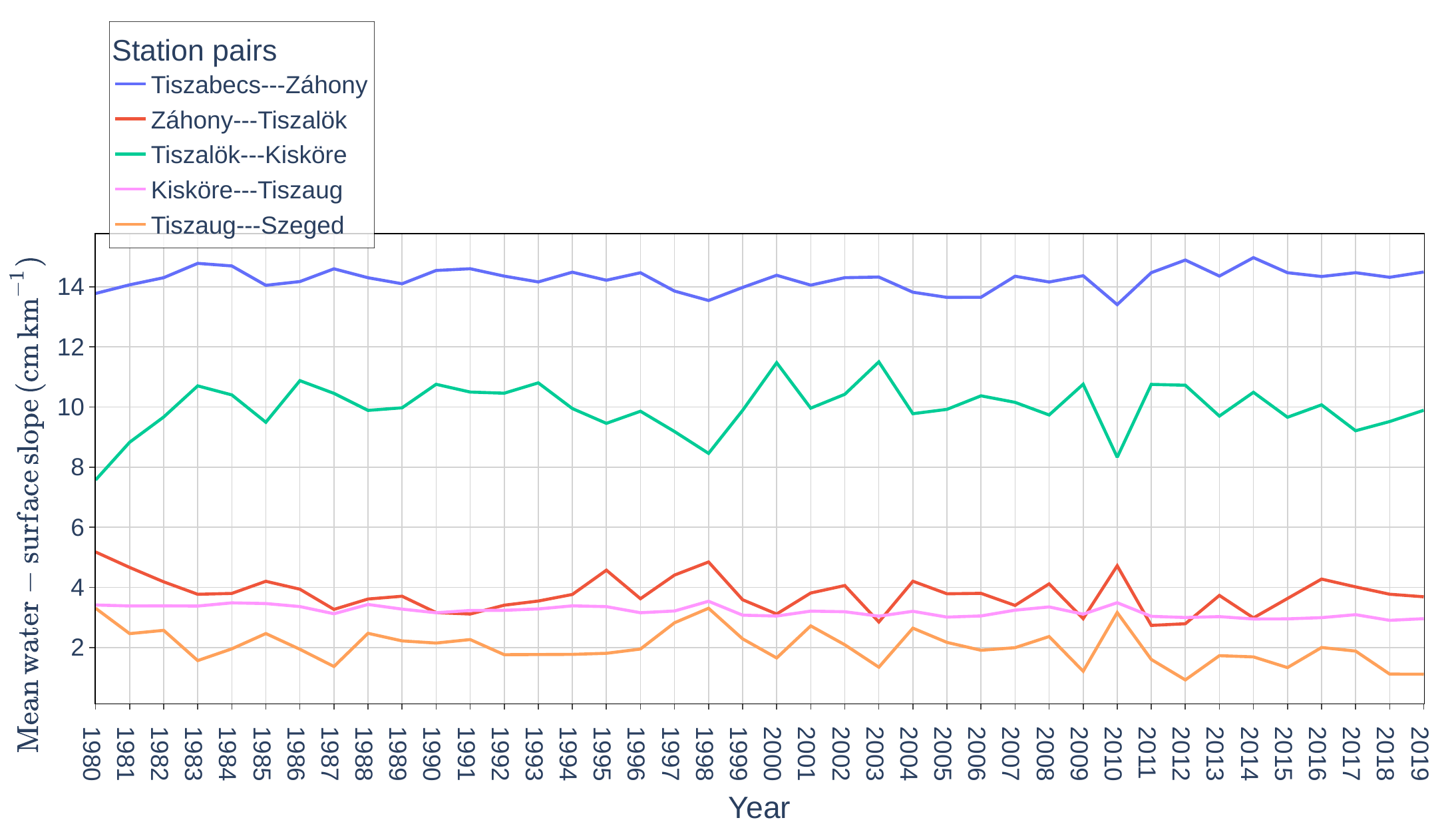}
            \caption{Mean water-surface slope of the five investigated sections of the Tisza River between 1980 and 2019.}
            \label{fig:slope_sections}
        \end{figure}

        To provide physical context for these temporal patterns, the mean water-surface slope was calculated for the same five river sections. The resulting annual series are shown in Figure~\ref{fig:slope_sections}.
        
        Figure~\ref{fig:slope_sections} indicates persistent longitudinal differences in water-surface slope. The Tiszabecs--Záhony section has consistently the highest values, generally around 14--15~$\mathrm{cm\,km}^{-1}$. The Tiszalök--Kisköre section shows intermediate values, mostly around 9--11~$\mathrm{cm\,km}^{-1}$, whereas substantially lower slopes characterise the Záhony--Tiszalök and Kisköre--Tiszaug sections. The lowest values occur predominantly along the Tiszaug--Szeged section.
        
        The comparison of Figures~\ref{fig:fw_prop_stat_y} and~\ref{fig:slope_sections} provides a reach-scale hydraulic context for interpreting the graph-derived propagation times. However, water-surface slope and peak-to-peak propagation time should not be interpreted as directly interchangeable measures, since the latter represents the temporal displacement of detected water-level peaks rather than the physical velocity of the flow.

    \subsection{Graph representation}

        \subsubsection{Station-level flood-wave propagation}

\begin{figure}[H]
                \centering
                \includegraphics[width=1\linewidth]{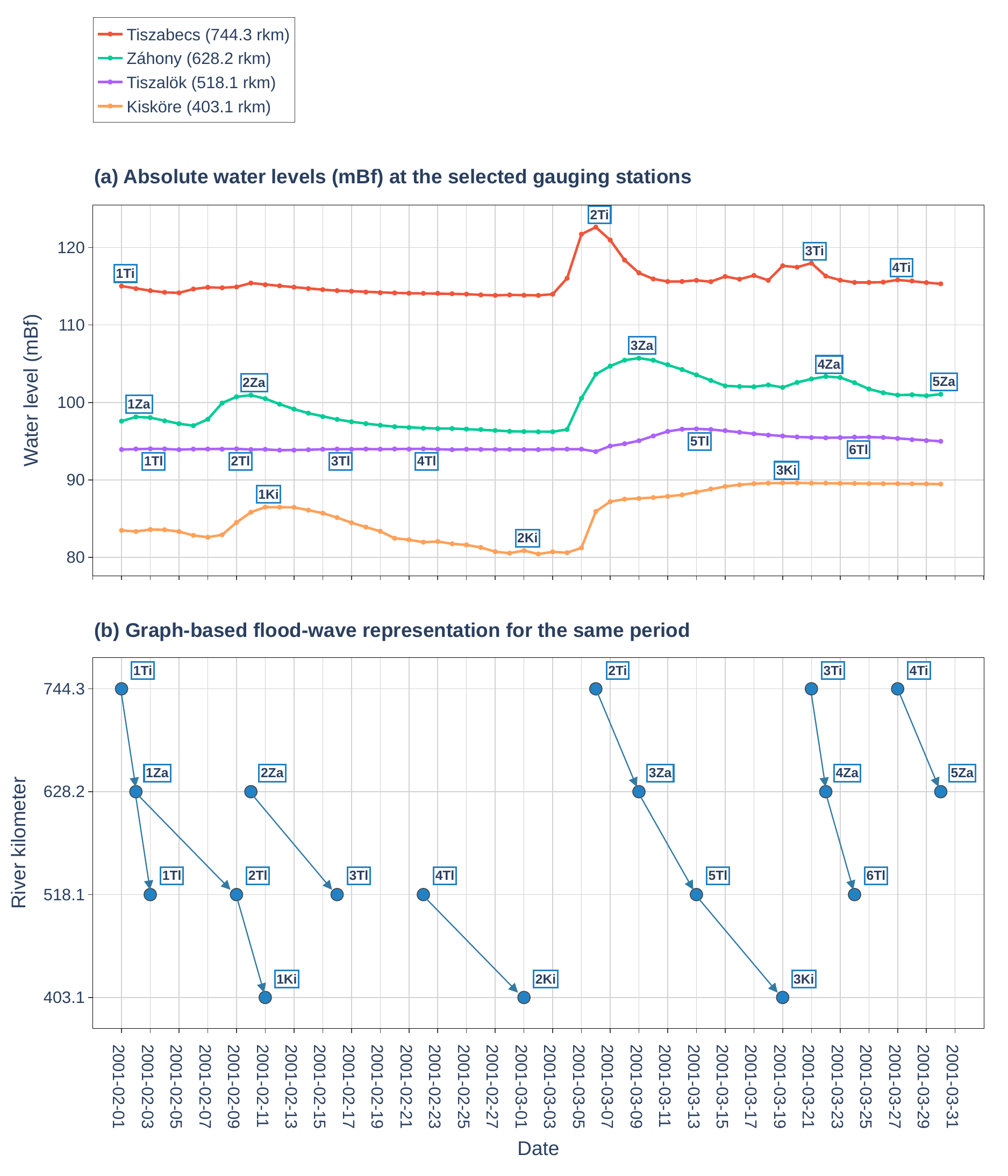}
                \caption{Comparison of absolute water-level time series and their graph-based representation for a selected period in 2001. (a) Water-level series and detected peaks at the selected gauging stations. (b) Corresponding station-level flood-wave graph, in which vertices represent detected peaks and directed edges indicate temporally admissible downstream associations.}
                \label{fig:flood_step_by_step}
            \end{figure}

            Figure~\ref{fig:flood_step_by_step} illustrates the relationship between the original water-level time series and the corresponding station-level graph for a selected period in 2001. The upper panel shows the absolute water-level series and detected peaks at Tiszabecs, Záhony, Tiszalök, and Kisköre, while the lower panel represents the same detected peaks as vertices positioned according to date and river kilometre.
            
            The example shows that detected peaks can form both complete and partial downstream propagation sequences. It also demonstrates that peak associations are not necessarily one-to-one: a detected peak may have more than one temporally admissible downstream connection. Such alternative associations remain explicitly represented rather than being resolved by an arbitrary selection.
            
            The station-level graph therefore provides a direct representation of complete, partial, and ambiguous propagation patterns that would otherwise have to be identified manually from several individual hydrographs.

        \subsubsection{Reduced graph}

\begin{figure}[H]
                \centering
                \includegraphics[width=1\linewidth]{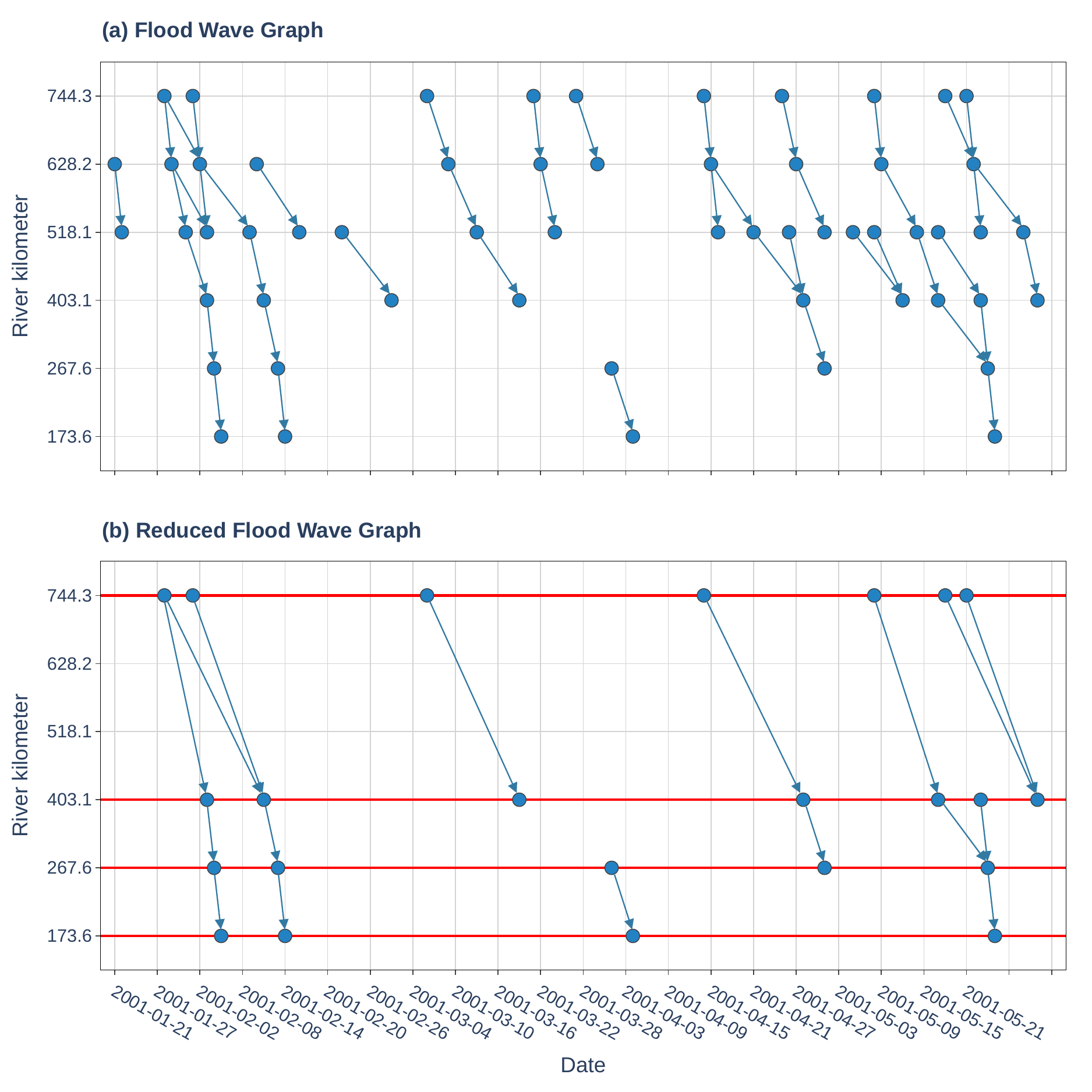}
                \caption{Comparison of the full and reduced flood-wave graphs for a selected period in 2001. (a) Full graph showing peak associations across the six-station monitoring sequence. (b) Reduced graph retaining selected section-boundary stations while preserving connections that are continuously traceable through the omitted intermediate stations.}
                \label{fig:fwg_vs_reduced_fwg}
            \end{figure}

            The six-station monitoring network allows graph reduction to be demonstrated at different spatial scales along the investigated Tiszabecs--Szeged reach. Figure~\ref{fig:fwg_vs_reduced_fwg} compares the full station-level graph with a reduced representation for the same period.
            
            In the reduced representation, only selected section-boundary stations are retained as displayed vertices. A directed edge between two retained stations is present only when the corresponding source and destination peaks are connected by a continuous directed path through the intervening stations in the original graph. Intermediate vertices are therefore omitted from the visualization but remain part of the condition required for establishing the reduced connection.
            
            Figure~\ref{fig:fwg_vs_reduced_fwg} demonstrates that the reduction can be applied at different spatial scales within the same six-station network. This enables the detailed station-level propagation structure to be simplified according to the river sections of interest while preserving the information required to verify continuous upstream-to-downstream traceability.

\section{Discussion}

    The results demonstrate that the proposed graph-based framework provides a reproducible way to extract and compare flood-wave propagation structures from long-term, multi-station water-level records. Automated event identification has become increasingly important in hydrology because manually separating events from continuous time series is difficult to reproduce and may introduce substantial subjectivity. Previous studies have therefore developed automated procedures for separating rainfall--runoff or flood events and extracting their characteristic properties from long records \citep{Tarasova2018,Fischer2021,Giani2022,Zhang2021}. The present approach follows the same general objective of reproducible event extraction, but addresses a different problem: instead of identifying isolated events within a single hydrograph, it focuses on associating water-level peaks across an ordered sequence of gauging stations and representing their possible downstream propagation within a directed graph.

    This distinction is important because downstream peak associations are not necessarily one-to-one. Flood-wave transformation, overlapping events, and the temporal proximity of multiple peaks may result in more than one admissible downstream association. Rather than resolving such cases by imposing a unique match, the proposed framework retains alternative connections explicitly within the graph. This provides a formal representation of uncertainty in peak association and allows complete, partial, and branching propagation structures to be analysed within the same framework. In this respect, the approach differs from conventional event-separation procedures, which primarily aim to partition continuous records into individual events \citep{Tarasova2018,Fischer2021,Giani2022,Zhang2021}.

    The transformation of hydrological time series into graph structures has previously been shown to provide information that is not immediately accessible from the original temporal signal. Visibility-graph approaches, for example, have been used to characterize river-flow fluctuations and streamflow dynamics by mapping time-series observations into complex networks \citep{Braga2016,Ghimire2020}. Large graph representations have also been applied to the organization and analysis of hydrological modelling data \citep{Leonard2017}. The graph proposed here serves a different purpose: its topology is defined directly by the spatial ordering of gauging stations and by temporally admissible downstream peak associations. Consequently, the resulting graph retains an explicit hydrological interpretation in both space and time, with vertices representing detected water-level peaks and directed edges representing possible downstream peak propagation.

    The section-scale results show that the same formal procedure can be applied consistently along the five consecutive river sections between Tiszabecs and Szeged. Characteristic peak-to-peak propagation times differ between sections and also show interannual variability. The corresponding water-surface-slope series provide additional physical context for these differences. The largest water-surface slopes occur along the Tiszabecs--Záhony section, whereas considerably lower values characterize several downstream sections. These spatial differences are consistent with the heterogeneous longitudinal hydraulic setting of the Tisza. However, the graph-derived peak-to-peak propagation times and water-surface slopes describe different properties and should not be interpreted as directly interchangeable quantities. The former represents the temporal displacement of detected water-level maxima, whereas the latter is a reach-scale hydraulic descriptor.

    An important practical outcome of the methodology is the possibility of constructing an automated flood-wave event database. Large-sample hydrological studies have demonstrated the value of automated event extraction for producing consistent event archives from long observational records. For example, an automated procedure was used to analyse more than 220,000 rainfall--runoff events across 185 catchments \citep{Tarasova2018}, while an automated flood-event identification procedure was validated using data from more than 400 stations \citep{Zhang2021}. In the present framework, an analogous database can be generated for flood-wave propagation: each graph-defined flood wave can be associated with its source and destination stations, peak dates, peak-to-peak propagation time, corresponding river section, and graph connectivity. Such a database would provide a reproducible basis for long-term analysis that would be difficult to construct consistently through manual matching of hydrograph peaks.

    A second application is section-scale monitoring. Annual or seasonal flood-wave counts, average peak-to-peak propagation times, and apparent propagation speeds can be calculated using identical rules for each investigated section. These indicators can be used to identify years or river sections in which propagation characteristics differ from their long-term behaviour. This is conceptually similar to large-sample event-based hydrological analyses, where automatically extracted event characteristics are used to investigate spatial and temporal variability \citep{Tarasova2018,Giani2022}. The graph-based representation extends this concept by retaining the longitudinal relationship between events detected at different monitoring stations.

    The framework may also support the retrospective evaluation of hydrological forecasts and hydrodynamic model results. Automated flood-event characterization has previously been identified as an important basis for model validation and comparative hydrology \citep{Fischer2021}. The graph-derived flood-wave database provides empirical peak-to-peak propagation times between gauging stations and across selected river sections. These quantities cannot replace physically based hydrodynamic simulations and should not be interpreted as hydraulic flow velocities. They can, however, provide independent observation-based reference information against which the timing of modelled or forecast flood peaks can be evaluated.

    The graph representation also provides a mechanism for identifying events that may require more detailed investigation. Branching structures, partial paths, missing connections, or multiple admissible downstream associations indicate periods in which the sequence of observed water-level peaks cannot be represented by a single unambiguous downstream pathway. These structures should not automatically be interpreted as evidence of a specific hydraulic process, since several mechanisms may produce similar patterns in observed water levels. Instead, they can be used as objective screening criteria for selecting complex periods for subsequent hydrological or hydraulic analysis. The reduced graph complements this functionality by allowing the spatial scale of the analysis to be changed while still requiring continuous connectivity through the intermediate gauging stations.

    The present results also highlight several methodological limitations. First, graph construction depends on the selected values of $\delta$, $\alpha$, and $\beta$. Parameter choice is a general concern in automated hydrological event identification, and previous studies have shown that event definitions and resulting characteristics can depend on methodological thresholds and temporal resolution \citep{Tarasova2018,Giani2022}. A systematic sensitivity analysis of the graph parameters is therefore an important next step for evaluating the robustness of the derived flood-wave structures.

    Second, the use of daily observations limits the temporal precision of the estimated peak-to-peak propagation times. The importance of temporal resolution has also been demonstrated in graph-based streamflow analysis, where the characteristics inferred from horizontal visibility graphs were shown to vary systematically with the temporal scale of the input streamflow series \citep{Ghimire2020}. Similarly, temporal resolution has been shown to influence hydrological event identification and associated response-time estimates \citep{Giani2022}. In the present application, daily data are suitable for analysing multi-day propagation along the selected station sequence, but sub-daily observations would allow shorter travel-time differences and more detailed propagation structures to be resolved.

    Finally, the current formulation represents propagation along a predefined sequence of main-channel gauging stations and does not explicitly model tributary connections. Tributary inflows, backwater effects, and local hydraulic controls may therefore influence the observed water-level peaks and the resulting graph structure without being represented as separate graph branches. Extending the formalism to branching river networks would allow tributary stations and confluences to be incorporated explicitly and would represent a natural development of the present approach.

    Overall, the proposed method complements existing automated hydrological event-identification approaches by adding an explicitly spatial and relational representation of flood-wave propagation. Its principal contribution is not simply the automatic detection of water-level peaks, but the transformation of those peaks into a directed graph in which alternative downstream associations, longitudinal connectivity, flood-wave equivalence classes, and reduced section-scale representations can be handled within a single formal framework. This provides a reproducible computational basis for constructing flood-wave event archives, comparing river sections, analysing long-term propagation patterns, screening complex events, and supporting the evaluation of hydrological forecasts and hydrodynamic model results.

\section{Conclusion}

    This study introduced a graph-based framework for the reproducible identification and analysis of flood-wave propagation patterns from long-term, multi-station water-level time series. The method transforms detected water-level peaks into vertices of a directed graph and represents temporally admissible downstream peak associations as directed edges. Flood waves are therefore treated as formal graph-derived objects rather than as manually matched events in individual hydrographs. A central feature of the framework is that alternative downstream associations are retained instead of being reduced to a single forced correspondence.

    The application to the Tiszabecs--Szeged reach of the Tisza River demonstrated that the same formal rules can be applied consistently across five consecutive river sections to derive comparable flood-wave counts, peak-to-peak propagation times, apparent propagation speeds, and annual propagation statistics. These quantities represent the temporal relationships between detected water-level peaks and should not be interpreted as hydraulic flow velocities. The graph representation also preserves complete, partial, and branching propagation structures, thereby retaining information on ambiguous peak associations that would otherwise be difficult to represent systematically.

    The graph-reduction procedure provides an additional level of flexibility by allowing the analysis to focus on selected section-boundary stations while preserving the requirement for continuous connectivity through the omitted intermediate stations. This enables the same underlying graph to be examined at different spatial scales without discarding the longitudinal continuity of the identified flood-wave paths.

    The proposed framework provides a reproducible computational basis for constructing flood-wave event databases, comparing river sections, analysing long-term propagation characteristics, screening complex or uncertain events, and supporting the retrospective evaluation of hydrological forecasts and hydrodynamic model results. Further work should focus on systematic sensitivity analysis of the parameters $\delta$, $\alpha$, and $\beta$, the use of higher temporal-resolution observations, and the extension of the formalism to branching river networks.
    
\appendix    
    \section{Proof of Lemma \ref{distlem}}
        \begin{proof}
            For $t > \tau$, if $x_{t}\left( s \right)$ is a $\delta$\textit{-peak}, then the previous $\delta$ readings are strictly smaller than $x_{t}\left( s \right)$, so for all $i \in \mathbb{N}_{t-\delta,t-1}$, we have $x_i\left( s \right) < x_t\left( s \right)$.
            
            Suppose that $x_{\tau}\left( s \right)$ is one of those previous $\delta$ values, i.e. $t - \tau \leq \delta$ and thus $\tau \in  \mathbb{N}_{t-\delta,t-1}.$ Since $x_{\tau}\left( s \right)$ is considered to be a $\delta$\textit{-peak}, thus all $\delta$ values following $x_{\tau}\left( s \right)$ are not greater, i.e. for all $ j \in \mathbb{N}_{\tau + 1,\tau + \delta}$, we have $x_j\left( s \right) \leq  x_{\tau}\left( s \right)$. Note that  $t \in \mathbb{N}_{\tau + 1,\tau + \delta}$, implying $x_{\tau}\left( s \right) <  x_{t}\left( s \right)$ and $x_{t}\left( s \right) \leq x_{\tau}\left( s \right)$ leading to a contradiction, thus $ t - \tau > \delta$ holds. 
            
            The other direction can be proven analogically.
        \end{proof}

    \section{Proof of Theorem \ref{outdeg}}
        \begin{proof}
                The essence of the proof is using Lemma \ref{distlem}. Let us consider a vertex $v \in \mathbf{V}_{k, l} \left( \delta \right)$.
                
                First, we assume that $\beta - \alpha < \delta +1$. We know that two $\delta$\textit{-peaks} are at least $\delta + 1$ days apart; see Lemma \ref{distlem}. If $\beta - \alpha < \delta + 1$, then we can have at most one $\delta$\textit{-peak} inside a window with a width of $\beta - \alpha$ (since the window size is shorter than the minimal distance between $\delta$\textit{-peaks}). This implies that we can have at most one outbound edge from $v$, thus 
                $$ \mathrm{deg}^{+} \left( v \right) \leq 1 = \floor*{\dfrac{\beta - \alpha}{\delta + 1}} + 1 $$ 
                holds.
                
                Second, we consider $\beta - \alpha \geq \delta + 1$. 
                Let us assume, that $\beta - \alpha = (Q-1)\cdot (\delta + 1) + R$, where $Q,R \in \mathbb{N}_0$, $Q\geq 2$ and $0\leq R < \delta + 1$. This gives, that at most $Q$ $\delta$\textit{-peaks} can fit into a window of width $\beta - \alpha$, i.e. 
                
                \begin{align*} 
                Q - 1 &\leq  \dfrac{\beta - \alpha}{\delta + 1} \\
                Q &\leq  \dfrac{\beta - \alpha}{\delta + 1} + 1 \\
                Q &\leq \floor*{\dfrac{\beta - \alpha}{\delta + 1}} + 1
                \end{align*}
                follows, since $Q$ is an integer. 
                However, if for the vertex $v$, the number of $\delta$\textit{-peaks} found for a window of size $\beta - \alpha$ is $Q$, then the outbound degree equals to this value, i.e.
                $$ \mathrm{deg}^{+}(v) = Q \leq \floor*{\dfrac{\beta - \alpha}{\delta + 1}} + 1 $$ holds.
        \end{proof} 

    \section{Proof of Theorem \ref{indeg}}
        \begin{proof}
            The important observation here is, that if $u_1, u_2, \cdots, u_n$ vertices are the predecessors of $v$, then 
            \begin{equation}
                -\beta \leq \mathrm{dt}\left( u_i \right) - \mathrm{dt}\left( v \right) \leq -\alpha, \hspace{5mm} \forall i \in \mathbb{N}_{n},
                \label{eq:ineq}
            \end{equation}
            since $(u_i, v) \in \mathbf{E}_{k,l}\left(\alpha, \beta, \delta \right)$ for all $i \in \mathbb{N}_n$. Clearly, the vertices $\{u_i\}_{i\in\mathbb{N}_n}$ correspond to the same station, where the consecutive $\delta$\textit{-peaks} are separated by at least $\delta+1$ as we have seen in Lemma \ref{distlem}. Consequently, if $u_1^*$ is the vertex with the earliest associated date and similarly $u_n^*$ is the one with the latest date, then $\Delta = \mathrm{dt}(u_n^*) - \mathrm{dt}(u_1^*) \geq (n-1)\cdot (\delta + 1)$. Moreover, $\Delta$ cannot be larger than $\beta - \alpha$, since from Eq. \ref{eq:ineq} we have
            \begin{align*} 
                \mathrm{dt}\left( u_n^* \right) - \mathrm{dt}\left( v \right) &\leq -\alpha\\
                -\mathrm{dt}\left( u_1^* \right) + \mathrm{dt}\left( v \right) &\leq \beta 
            \end{align*}
            thus $\Delta = \mathrm{dt}\left( u_n^* \right) - \mathrm{dt}\left( u_1^* \right) \leq \beta - \alpha$.
            In summary, 
            $$(\mathrm{deg}^{-} \left( v \right) - 1)\cdot(\delta + 1) = (n-1)\cdot(\delta + 1) \leq \Delta \leq \beta - \alpha,$$
            which can be arranged according to the theorem's statement.
        \end{proof}

    \section{Proof of Theorem \ref{dag}}
        \begin{proof}
            We have to show that the directed graph $\mathbf{G}_{k, l}\left(\alpha, \beta, \delta \right)$ does not contain any directed cycles.
            Let us consider any directed path $\left( u_1, u_2, \cdots, u_n \right)$ from $\mathbf{G}_{k, l}\left(\alpha, \beta, \delta \right)$. From the previous statements, we get
            $$\mathrm{s}\left( u_{1} \right)\rightsquigarrow \mathrm{s}\left( u_{2} \right), \mathrm{s}\left( u_{2} \right)\rightsquigarrow \mathrm{s}\left( u_{3} \right), \cdots, \mathrm{s}\left( u_{n-1} \right)\rightsquigarrow \mathrm{s}\left( u_{n} \right),$$ moreover we have
            $$\mathrm{s}\left( u_{1} \right) \neq \mathrm{s}\left( u_{2} \right) \neq \mathrm{s}\left( u_{3} \right) \neq \cdots \neq  \mathrm{s}\left( u_{n} \right),$$ 
            since $\left( u_1, u_2, \cdots, u_n \right) $ is a characteristic path. This implies that no path contains the same vertex twice; thus, we cannot have a directed cycle. This gives, that $\mathbf{G}_{k, l}\left(\alpha, \beta, \delta \right)$ is a directed acyclic graph. 
        \end{proof}
    
\printcredits

\section*{Code availability}

    The source code implementing the graph-based flood-wave analysis presented in this study is openly available in the \textit{Flood Wave Graphs} repository:

    \noindent \url{https://github.com/Water-Data-driven-Research/flood-wave-graphs}

    \noindent The accompanying visualization tools are available in the \textit{Flood Wave Graphs Visualization} repository: 

    \noindent \url{https://github.com/Water-Data-driven-Research/flood-wave-graphs-visualization}

    \noindent Both repositories are distributed under the Apache License 2.0. The software is implemented in Python and was developed and tested with Python 3.11. The required dependencies and their tested versions are provided in the corresponding \texttt{requirements.txt} files. No specialized hardware is required. 

    \noindent The complete analysis workflow used to reproduce the principal results and figures presented in this study is available as a Google Colab notebook:

    \noindent\url{https://colab.research.google.com/drive/11my8cGuEI4j3jrAZt5O5dYvYOpvY2G9Y?usp=sharing}

    \noindent The Tisza River water-level data used in the study are publicly available at:

    \noindent \url{https://drive.google.com/drive/folders/110A_aN_iSaEd1BeIcfQtHtLA4tiiGbL0?usp=sharing}

\bibliographystyle{cas-model2-names}

\bibliography{cas-refs}



\end{document}